\documentclass[aps,prl,superscriptaddress,amsmath,amssymb,reprint]{revtex4-2}
\usepackage{orcidlink}
\usepackage{graphicx}
\usepackage{txfonts}

\usepackage[T1]{fontenc}
\usepackage{lmodern}

\usepackage{hyperref}
\hypersetup{colorlinks=true,
linkcolor=[rgb]{0.22,0.19,0.92},
urlcolor=[rgb]{0.22,0.39,0.95},
citecolor=[rgb]{0,0.6,0.6}}

\newcommand{\prlsection}[1]{\textbf{\textit{#1.}}}

\begin{document}
\title{Current Fluctuations in Active Ideal Gases from Phase-Space Hydrodynamics}

\author{Kapil Sharma~\orcidlink{0009-0005-9232-9616}}
\thanks{These authors contributed equally to this work.}
\affiliation{Department of Theoretical Physics, Tata Institute of Fundamental Research, Homi Bhabha Road, Mumbai 400005, India.}
\author{Sandeep Jangid~\orcidlink{0009-0002-3606-2580}}
\thanks{These authors contributed equally to this work.}
\affiliation{Department of Theoretical Physics, Tata Institute of Fundamental Research, Homi Bhabha Road, Mumbai 400005, India.}
\author{Anweshika Pattanayak} 
\affiliation{Department of Theoretical Physics, Tata Institute of Fundamental Research, Homi Bhabha Road, Mumbai 400005, India.}
\author{Thibaut Arnoulx de Pirey}
\affiliation{ Institut de Physique Théorique, CEA Saclay and CNRS (UMR 3681), Gif-sur-Yvette, 91190, France.}
\author{Juliane Klamser}
\affiliation{Laboratoire Charles Coulomb (L2C), Université de Montpellier and CNRS (UMR 5221), 34095 Montpellier, France.}
\author{Tridib Sadhu~\orcidlink{0000-0003-0390-6257}} 
\affiliation{Department of Theoretical Physics, Tata Institute of Fundamental Research, Homi Bhabha Road, Mumbai 400005, India.}

\date{December 31, 2026}

\begin{abstract}
Macroscopic fluctuation theory (MFT) provides a hydrodynamic framework for characterizing large-scale non-equilibrium fluctuations for diffusive systems and for ballistic transport. Its extension to active matter has so far been limited to lattice models with a particular scaling of rates. We formulate an active MFT for standard off-lattice active ideal gases, in single-particle phase space, at the length scale set by the thermal noise. We illustrate the theory for run-and-tumble particles and active
Ornstein--Uhlenbeck particles by deriving the large deviations of the
time-integrated current, valid across all dynamical regimes from
thermal diffusion through persistent motion to long-time diffusion,
together with the optimal histories that realize them. Our phase-space construction incorporates the known hydrodynamics of interacting active lattice gases and places lattice and off-lattice models in a common framework.
\end{abstract}
\maketitle
A swimming bacterium, a catalytic Janus colloid, a vibrated granular disk
and a starling in a flock all convert energy from their surroundings into
self-propelled motion that persists before being
randomized~\cite{ramaswamy2010mechanics,2013_Marchetti_Hydrodynamics,2017_ramaswamy_Active,2012_romanczuk_active,2003_schweitzer_brownian,2007_howse_SelfMotile,2007_golestanian_designing,2010_mirkovic_fuel,2010_Deseigne_collective,2008_ballerini_Interaction,2012_vicsek_collective}. Driven at the scale of each particle, such active systems show collective
behaviour without an equilibrium
counterpart~\cite{Fily_2012,2015_Cates_Motility,2015_solon_Active}. 
A natural starting point for describing this emergent behaviour is hydrodynamics~\cite{1980_Lifshitz_Statistical,1991_Spohn_Large,1999_Kipnis_Scaling,2006_Zarate_Hydrodynamic,2020_Gromov_Fracton,2024_Wienand_Emergence}, which seeks a reduced description in terms of slow fields. In active matter, these are usually taken to be the number density and
the polarization, with equations built from phenomenological field
theories or by closing a hierarchy of moments~\cite{1995_toner_LongRange,1998_toner_Flocks,2005_toner_Hydrodynamics,2014_wittkowski_Scalar,2012_peshkov_Nonlinear,2013_bertin_Mesoscopic,2015_bertin_Comparison,2018_julicher_Hydrodynamic,2019_cates_Active,2022_bowick_Symmetrya}. They have provided key insight into collective phenomena such as motility-induced phase separation~\cite{2015_Cates_Motility,2025_Cates_Active,2023_Omar_Mechanical} and flocking~\cite{2024_Chate_Dynamic,2025_Yang_Characteristics}. However, these effective theories have limitations~\cite{2026_burekovic_active,Dinelli_2024}. For example, ad hoc closures of hierarchies in constructing such theories miss  collective patterns~\cite{2023_supekar_learning}. Multiplicative noise at the hydrodynamic scale plays an important role~\cite{2019_partridge_critical} but is often ignored or introduced on phenomenological grounds~\cite{2018_solon_Generalized, 2015_Solon_from}. Moreover, these descriptions show quantitative discrepancies~\cite{Mahault_quantitative_2019,2018_tjhung_Cluster,Yan_stochastic_2025}. Even for an active ideal gas, we show~\cite{Supp_Mat} that two-field closures overestimate the mean
particle current at the persistence scale, by nearly $25\%$.

These limitations motivate a \emph{quantitative} fluctuating hydrodynamic theory of active
matter in which the transport coefficients and the noise follow from the
microscopic dynamics rather than being postulated or fitted, so that the
full statistics of fluctuations, and not only their scaling, are
predicted exactly in a controlled limit. Macroscopic fluctuation theory
(MFT) achieves this for passive diffusive
systems~\cite{2001_Bertini_Fluctuations,2011_Derrida_Microscopic,2015_Bertini_Macroscopic},
and its extension to active lattice gases has recently attracted
attention~\cite{2018_kourbane-houssene_Exact,2023_agranov_Macroscopic,2025_Mukherjee_Hydrodynamics,neville2025hydrodynamic,2024_redig_Stationary}. Analogous attempts for standard off-lattice
models~\cite{2015_barre_Motility,Dinelli_2024,2023_agranov_Macroscopic,2025_bebon_Thermodynamics,2026_burekovic_active,2018_solon_Generalizeda}
mostly seek a conventional active hydrodynamics in terms of the same two
fields~\cite{1998_toner_Flocks,2015_Cates_Motility,2009_bertin_Hydrodynamic,2019_partridge_critical},
relying on hierarchy closures or drift-diffusion
approximations~\cite{Dinelli_2024} valid in the long-time diffusive limit,
and thus miss the persistence scale, where atypical fluctuations may
generate distinct dynamical
phases~\cite{Takahiro_2019,Keta_2021,2023_agranov_Macroscopic,Dulaney_2020}.
How to capture the full statistics of macroscopic fluctuations within a
single hydrodynamic theory, from short-time thermal diffusion through
persistent motion to long-time diffusion, therefore remains open.

In this \emph{Letter}, we formulate a quantitative fluctuating hydrodynamic description of standard off-lattice models of active matter in the ideal-gas limit, providing key insights for extending the theory to interacting systems. The two central ideas are the following. First, we construct the hydrodynamics in single-particle phase space~\cite{2024_redig_Stationary}, rather than project it onto number density and polarization fields. Second, we take the hydrodynamic limit by rescaling space and time
diffusively with the length scale set by the thermal noise, while keeping
the persistence length comparable to it.

The resulting fluctuating hydrodynamics defines an active macroscopic
fluctuation theory (AMFT) in phase space, which we solve for two
standard models, active Ornstein--Uhlenbeck and run-and-tumble particles.
For the time-integrated current~\cite{2020_Banerjee_Current,2023_jose_Current,jangid_2026},
we obtain (i) closed-form cumulant generating functions, for both annealed
and quenched initial states, that hold at all times, from thermal
diffusion through persistent motion to long-time diffusion; (ii) the
optimal phase-space histories that realize atypical currents; and
(iii) for biased initial propulsion, a
fluctuation symmetry with a time- and activity-dependent shift.

In the following, we present the fluctuating hydrodynamics of a one-dimensional active ideal gas. The state of the $i^{\text{th}}$ particle is characterized by two variables: position $X_{i}$ and a self-propulsion velocity $V_{i}$. The position evolves according to
\begin{subequations}\label{eq: langevin}\begin{equation}\label{eq:Gen_langevian}
    \dot{X}_i(s) = V_i(s)  + \sqrt{2D} \, \xi_i(s)\,,
\end{equation}
where $D$ is the thermal diffusivity and $\xi_i $ is a Gaussian white noise with zero mean and unit covariance $\langle {\xi}_i(s) {\xi}_j(s') \rangle = \delta_{i j} \delta(s-s')$. Persistence arises from temporal correlations of the self-propulsion
velocity, which decay exponentially,
\begin{equation}\label{EQ:VelCorr}
  \langle V_i(s) V_j(s') \rangle = v_0^2\, \mathrm{e}^{-\frac{|s-s'|}{\tau}}\,\delta_{ij}\,,
\end{equation}\end{subequations}
where $v_0$ is the typical self-propulsion speed and $\tau$ is the persistence time. 

Equivalently, the many-particle dynamics can be written as a stochastic
equation for the single-particle phase-space density
$\Psi(X,V,s)=\sum_i\delta(X-X_i(s))\,\delta(V-V_i(s))$, following
Dean~\cite{1996_Dean_Langevin,2025_illien_Dean,Benichou_inter_2025}, as done earlier for ABPs~\cite{solon2015pressure2} and AOUPs~\cite{2021_martin_Statistical}. It obeys a
continuity equation in $(X,V)$ space,
\begin{equation}\label{eq: DK}
    \partial_s\Psi = -\boldsymbol{\nabla}\cdot\left(\boldsymbol{J}[\Psi]+\boldsymbol{\xi}\right)\,,
\end{equation}
where $\boldsymbol{J}$ and $\boldsymbol{\xi}$ are the deterministic and
stochastic parts of the phase-space current, whose form depends on the
model. See Supplemental Material~\cite{Supp_Mat} for details, including the Dean--Kawasaki formulation for jump processes.

Thermal noise and self-propulsion introduce two competing length scales:
the thermal length $\ell=\sqrt{D\tau}$, with $\sqrt{2}\,\ell$ the
root-mean-square distance a particle moves purely by diffusion in time $\tau$, and the persistence length $\ell_p=v_0\tau$ it self-propels in that time. Their ratio $\mathrm{Pe}=\ell_p/\ell$ is the P\'eclet number. We define rescaled coordinates $(x,u,t)\equiv \left(\tfrac{X}{\ell},\frac{V}{v_0},\tfrac{s}{\tau}\right)$, 
and the rescaled phase-space density $\psi(x,u,t)\equiv v_0\Psi (X,V,s)$, which by Eq.~\eqref{eq: DK} obeys
\begin{equation}\label{eq: FH_AMFT}
    \partial_t\psi(x,u,t) =  -\boldsymbol{\nabla} \cdot  \left(\boldsymbol{j}[\psi(x,u,t)] + 
   \boldsymbol{\eta}(x,u,t)\right)\,,
\end{equation}
where we write the deterministic phase-space current as $\boldsymbol{j} \equiv (j_{x}, j_{u}) $ and the phase-space noise as $\boldsymbol{\eta} \equiv (\eta_{x}, \eta_{u})$, which is local, conserved, and multiplicative in $\psi$. When $\ell\bar\rho(x)\gg1$, with $\bar\rho(x)$ the mean number density, so that
many particles lie within a distance $\ell$ everywhere, Eq.~\eqref{eq: FH_AMFT}
describes the fluctuating hydrodynamics of the non-interacting particles in Eq.~\eqref{eq: langevin}. Henceforth, large $\ell$ means $\ell\gg 1/\bar{\rho}(x)$. The rescaled coordinates $(x,u,t)$ are dimensionless by construction, and
our results depend only on the parameters $\ell$, $\bar\rho$, and $\mathrm{Pe}$. 

As explicit examples, we consider two standard one-dimensional active matter models: active Ornstein--Uhlenbeck particles (AOUPs)~\cite{2021_martin_Statistical} and run-and-tumble particles (RTPs)~\cite{2015_solon_Active,2018_malakar_Steady}.
For AOUPs, $V$ evolves according to an Ornstein--Uhlenbeck process,
$\tau \dot{V}_i = - V_i + \sqrt{2 \tau v_0^2} \, \chi_i(s)$, where $\chi_i(s)$ is a Gaussian white noise with zero mean and covariance $\langle \chi_i(s) \chi_j(s') \rangle = \delta_{i j} \delta(s-s')$. For RTPs, $V=\pm v_0$, where the sign denotes the direction of motion. The velocity flips sign at random times, following a Poisson process with rate $\alpha = 1/(2 \tau)$. Applying Dean's construction~\cite{1996_Dean_Langevin,2025_illien_Dean}
to these dynamics gives~\cite{Supp_Mat} the deterministic currents
\begin{equation}\label{eq:J det}
    j_x = -\partial_x \psi + \mathrm{Pe}\,u\,\psi\,, \quad j_u =\begin{cases}
    -\partial_u \psi - u\psi\,,&\text{AOUP}, 
    \\
    \frac{1}{2}\psi\,, &\text{RTP}.
\end{cases}
\end{equation}
Note that for RTPs, $u=\pm 1$, so that $\partial_u$ in Eq.~\eqref{eq: FH_AMFT} is a discrete derivative, $\partial_{u} \psi(x, u, t) = \psi(x, u, t) -  \psi(x, - u, t)$.

For both models, the spatial component $\eta_x$ of the noise in
Eq.~\eqref{eq: FH_AMFT} is Gaussian with zero mean and covariance
\begin{equation}\label{eq: noise_x}
  \langle\eta_x(z)\,\eta_x(z')\rangle = \frac{2}{\ell}\,\psi(z)\,\delta(z-z')\,,
\end{equation}
where $z=(x,u,t)$ and $\delta(z-z')=\delta(x-x')\,\delta(u-u')\,\delta(t-t')$,
with $\delta(u-u')\equiv\delta_{u,u'}$ for RTPs. The statistics of
$\eta_u$ depend on the self-propulsion dynamics. For AOUPs, $\eta_u$ is
Gaussian, independent of $\eta_x$, and has the same covariance. For RTPs,
it is a zero-mean Poissonian white noise~\cite{Supp_Mat} with rate $\ell\psi/2$ and jump
size $1/\ell$, independent of $\eta_x$.

While Eq.~\eqref{eq: FH_AMFT} follows exactly from Eq.~\eqref{eq: DK} by rescaling, treating it as a hydrodynamic theory at the thermal scale $\ell$ relies on $\ell\bar{\rho}$ being large. The noise is then weak, with covariance of order $1/\ell$~[Eq.~\eqref{eq: noise_x}], and this gives rise
to dynamical large deviations of $\psi(x,u,t)$~\cite{2011_Derrida_Microscopic,2015_Bertini_Macroscopic}. 
As in conventional MFT, these fluctuations are described by a Martin--Siggia--Rose action $S[\psi,\hat{\psi}]$~\cite{1973_Martin_Statistical,1976_Janssen_On,1978_Dominicis_Dynamics,1978_Dominicis_Field}, with response field $\hat{\psi}$ and path-integral weight $\mathrm{e}^{-\ell S[\psi,\hat{\psi}]}$. This phase-space description, Eq.~\eqref{eq: FH_AMFT}, captures the full statistics of macroscopic fluctuations, from short-time thermal diffusion through
persistent motion to long-time diffusion. We demonstrate this by computing the statistics of a standard probe of nonequilibrium fluctuations~\cite{Derrida_2009,Derrida_MFT_2009,Baruch_2012,Dean_Effusion_2023,2025_Sharma_Large}, the time-integrated particle current $Q_T$ across the origin on the
infinite line during the rescaled time interval $t\in[0,T]$, i.e., over a
physical time $\tau T$.
The integrated current is the change in particle number to the right of the origin. In terms of the rescaled phase-space density, it is 
\begin{equation}\label{eq: current_defined}
    Q_T = \ell \int_{-\infty}^{\infty} \mathrm{d}u \int_{0}^{\infty} \mathrm{d}x \left[  \psi(x,u,T) - \psi(x,u,0) \right]\,.
\end{equation} 

\prlsection{Active MFT for AOUPs} The full statistics of $Q_T$ are given by the cumulant generating function (CGF),
\begin{equation}\label{eq: mu_an}
\mu(\lambda)=\log{\overline{{\left<\mathrm{e}^{\lambda Q_T}\right>}}}\,,
\end{equation}
where the overbar denotes the average over initial conditions and $\langle \cdots \rangle$ the average over the stochastic evolution for a given initial state. Since $Q_T$ in Eq.~\eqref{eq: current_defined} depends only on the initial and final states, the generating function can be written as
\begin{equation}
    \overline{{\left<\mathrm{e}^{\lambda Q_T}\right>}} = \int \mathcal{D}\psi_0 \, \mathcal{D}\psi_T\, P[\psi_0] \mathcal{P}(\psi_0\to\psi_T) \mathrm{e}^{\lambda Q_T}\,,
    \label{eq: explicit CGF}
\end{equation}
where $\mathcal{P}(\psi_0\to\psi_T)$ is the transition probability from $\psi_{0}$ at $t=0$ to  $\psi_T$ at $t=T$, and $P[\psi_0]$ is the probability of the initial state.

We prepare the initial state with mean phase-space density $\bar{\psi}(x,u)= \bar{\rho}(x)\bar{m}(u)$: particle positions form a Poisson point process with average number density $\bar{\rho}(x)$, and their velocities are drawn independently from the stationary distribution $\bar{m}(u)$ of the self-propulsion velocity. This gives the large-deviation form
$P[\psi_0]\simeq \mathrm{e}^{-\ell\mathcal{F}[\psi_0]}$ for any smooth profile
$\psi_0(x,u)$, where
$\mathcal{F}[\psi_0]=\int\mathrm{d}x\,\mathrm{d}u\,[f(\psi_0)-f(\bar\psi)-(\psi_0-\bar\psi)f'(\bar\psi)]$,
with $f(r)=r\log r-r$ the free energy density of an ideal gas, so that $\mathcal{F}$ is the relative entropy of $\psi_0$ with
respect to $\bar\psi$. This generalizes the passive
result~\cite{2007_Derrida_Non,2025_kethepalli_Ballistic,Supp_Mat} and is
the only step that requires a smooth profile, while 
the evolution~\eqref{eq: FH_AMFT} is exact even for delta-peaks.

For the stochastic evolution~\eqref{eq: FH_AMFT}, the transition probability $\mathcal{P}$ has the path-integral representation 
\begin{equation}\label{eq: path_probability}
    \mathcal{P} = \int_{\psi_{0}}^{\psi_{T}}\mathcal{D}[\psi]\left< \prod_{x,u,t} \delta \Big(\partial_t\psi +\boldsymbol{\nabla} \cdot\left(\boldsymbol{j}[\psi] +\boldsymbol{\eta}\right) \Big)\right>\,,
\end{equation}
where the average is taken over all noise histories $\boldsymbol{\eta}$ between the initial and final times. 
Writing each delta function as an integral over a response field
$\hat\psi$,
$\delta(y)=\frac{1}{2\pi i}\int_{-i\infty}^{i\infty}\mathrm{d}\hat\psi\,\mathrm{e}^{-y\hat\psi}$,
averaging over the noise~\eqref{eq: noise_x}, and
rescaling $\hat\psi\to\ell\hat\psi$, as is standard~\cite{Krapivsky2015melting}, gives
\begin{subequations}\label{eq: transition_action}
\begin{equation}
    \mathcal{P} = \int_{\psi_0}^{\psi_T} \mathcal{D}[\psi, \hat{\psi}] \,\mathrm{e}^{-\ell S[\psi, \hat{\psi}]}\,,
\end{equation}
with the AMFT action
\begin{equation}
    S \!=  \!\!\int_{0}^{T} \!\!\mathrm{d}t \!\! \int\! \mathrm{d}x\mathrm{d}u \big( \hat{\psi}\partial_t \psi+\hat{\psi}\boldsymbol{\nabla}\, \!\cdot \,
    \!\boldsymbol{j}[\psi] - \psi \boldsymbol{\nabla}\hat{\psi}\, \!\cdot \, \!\boldsymbol{\nabla}\hat{\psi} \big)\,,
\end{equation}
\end{subequations}
where $\boldsymbol{j}[\psi]$ is the AOUP current given in Eq.~\eqref{eq:J det}.

Inserting Eq.~\eqref{eq: transition_action} into Eq.~\eqref{eq: explicit CGF} and combining the integrals over $\psi_0$ and $\psi_T$ into a single path integral with free endpoints, we write
\begin{equation}\label{eq: cgf_path}
    \overline{{\left<\mathrm{e}^{\lambda Q_T}\right>}} \simeq\int \mathcal{D}[\psi,\hat{\psi}]\mathrm{e}^{-{\ell}S_\lambda[\psi, \hat{\psi}]}\,,
\end{equation}
with an effective action $S_\lambda [\psi, \hat{\psi}] = -\lambda \tfrac{Q_{T}}{\ell}  + S[\psi, \hat{\psi}]+ \mathcal{F}[\psi_0]$.

For large $\ell$, the path integral~\eqref{eq: cgf_path} is dominated by its saddle point, i.e., by the most probable history
of $\psi$ that produces the current, which yields the CGF of Eq.~\eqref{eq: mu_an},
\begin{align}\label{eq: optimal_action}
    \mu(\lambda)\simeq- \ell\, S_\lambda[\psi, \hat{\psi}]\big|_{\rm saddle}\,.
\end{align}

This variational formulation is the active MFT, which, in principle, can be solved for an arbitrary initial state. Here, as a minimal nonequilibrium setup, we choose a domain-wall mean
number density $\bar\rho(x)=\rho_a\Theta(-x)+\rho_b\Theta(x)$, with
densities $\rho_a$ and $\rho_b$ to the left and right of the origin and
$\Theta(x)$ the Heaviside function, and $\bar m(u)=\mathrm{e}^{-u^2/2}/\sqrt{2\pi}$, the stationary distribution of the AOUP velocity.

\begin{subequations}\label{eq: EL_aoup}
The variational problem~\eqref{eq: optimal_action}, with the AOUP current in Eq.~\eqref{eq:J det}, gives the Euler--Lagrange equations
\begin{align}
    \partial_t \psi &= \mathcal{L}\psi - 2 \partial_x \left( \psi \partial_x \hat{\psi} \right) - 2 \partial_u \left( \psi \partial_u \hat{\psi} \right)\,,\label{eq: EL_1}\\
    \partial_t \hat{\psi}&= -\mathcal{L}^\dagger\hat\psi -\left( \partial_x \hat{\psi}\right)^2-\left( \partial_u \hat{\psi}\right)^2\,,\label{eq: EL_2} 
\end{align}\end{subequations}
where $\mathcal{L} = \partial_x^2  +\partial_u^2  - \mathrm{Pe} \, u \, \partial_x  + u\partial_u+1$ and $\mathcal{L}^\dagger$ is its adjoint. These equations are to be solved with the boundary conditions
\begin{subequations}\label{eq: bc_annealed}\begin{align}
    \hat{\psi}(x,u,0) &= \lambda \Theta(x) + \log\frac{\psi(x, u, 0)}{\bar{\psi}(x, u)} \,, \\
    \hat{\psi}(x,u,T) &= \lambda \Theta(x)\,,
\end{align}
which also follow from the variational problem.
\end{subequations}

\begin{figure*}
    \centering
    \includegraphics[width=0.99\linewidth]{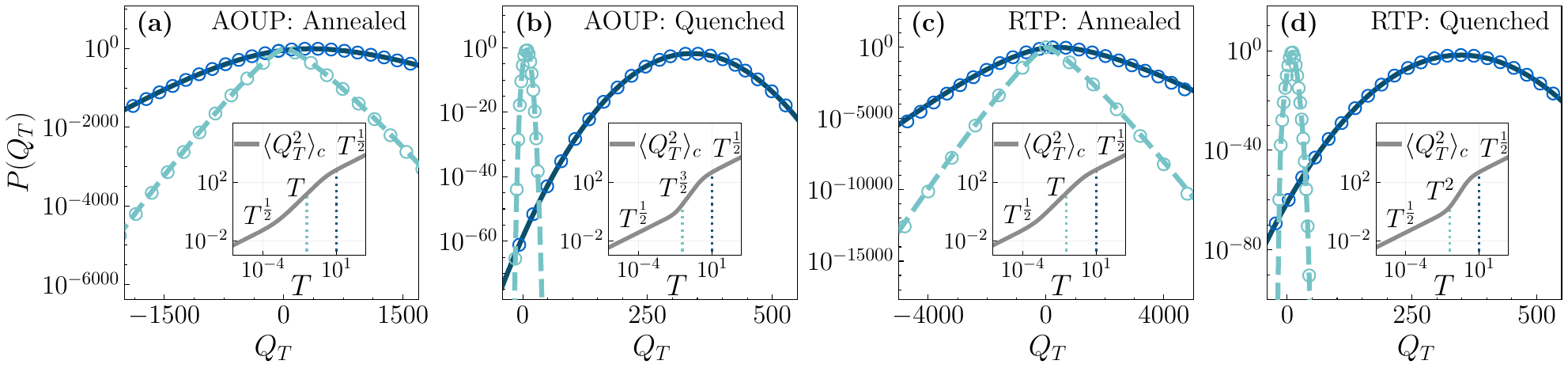}
    \caption{\emph{Distribution of the time-integrated current $Q_T$} for (a,b) AOUPs and (c,d) RTPs with different initial states. Lines: theory at $T=0.1$ (dashed) and $T=10$ (solid). Circles: importance-sampling simulations (End Matter). Insets: variance of $Q_T$ against $T$, showing the three dynamical regimes; dotted lines mark the two times of the main panels. Parameters: $\rho_{a}=3/2$, $\rho_b=1/2$, $\mathrm{Pe} = 44.7 $,  $D = 0.2$, and $\tau = 100$.}
    \label{fig:plots}
\end{figure*}
\begin{figure}
    \centering
    \includegraphics[width=0.99\linewidth]{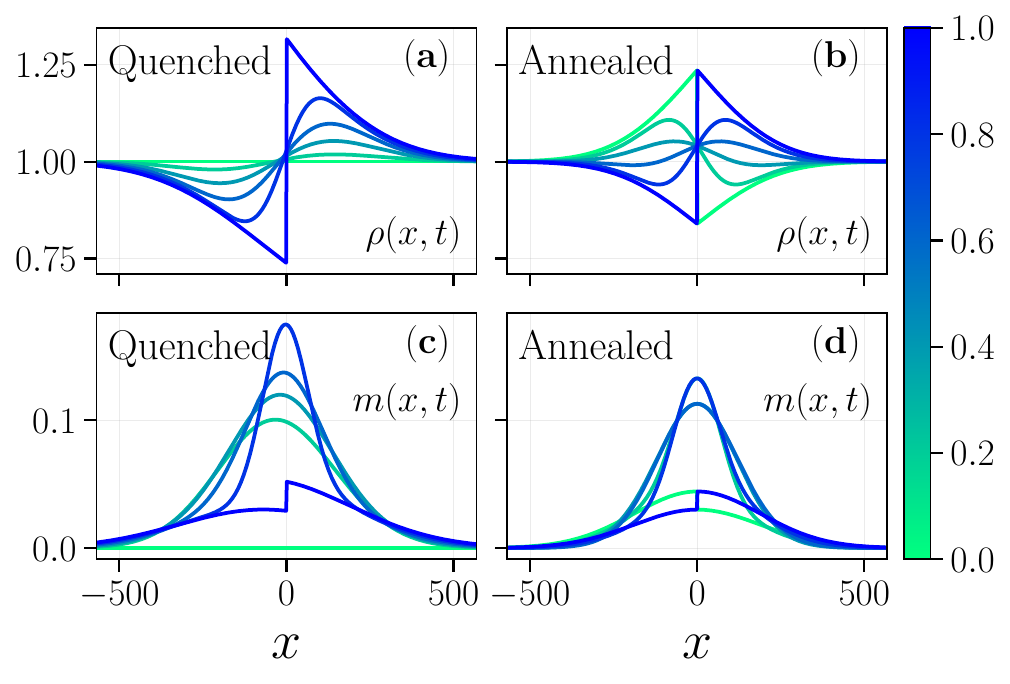}
    \caption{\emph{Optimal profiles for AOUPs.} Most likely evolution of (a,b) the
number density $\rho(x,t)$ and (c,d) polarization $m(x,t)$ conditioned on an
atypical current $Q_T=60\ell$, for different
initial states. Colours indicate time $t/T$ from green ($t=0$) to dark
blue ($t=T$).  Parameters: $\rho_a=\rho_b=1$ (zero mean
current), $\mathrm{Pe}=44.7$, $\ell=\sqrt{20}$, $T=10$.}
    \label{fig:optimal}
\end{figure}

This phase-space MFT is similar to ballistic MFT~\cite{2025_Doyon_BMFT,2025_kethepalli_Ballistic} for generalized hydrodynamics~\cite{2025_Doyon_Generalized}, but with noise in the evolution, which couples the two Euler--Lagrange equations~\eqref{eq: EL_aoup}. We solve these coupled nonlinear equations using a canonical transformation~\cite{Derrida_2009} $\hat{\phi} = \mathrm{e}^{\hat{\psi}}$ and ${\phi} = \psi\mathrm{e}^{-\hat{\psi}}$, which reduces them to two decoupled linear equations that we solve with the boundary conditions~\eqref{eq: bc_annealed}. Substituting the explicit solution into Eq.~\eqref{eq: optimal_action}, we obtain the CGF in closed form,
\begin{subequations}\label{eq:cgf aoup anneal}\begin{equation}\label{eq: result_AOUP_aa}
    \mu_{\mathrm{AOUP}}(\lambda) = \frac{{\ell\,\tilde{\kappa}}_{T}}{\sqrt{2 \pi}} \left( \rho_a (\mathrm{e}^{\lambda}-1) + \rho_b (\mathrm{e}^{-\lambda}-1)\right)\,,
\end{equation}
where
\begin{equation}
    \tilde{\kappa}_t^2 = 2t + 2\,\mathrm{Pe}^2\,(t+\mathrm{e}^{-t}-1)
\end{equation}\end{subequations}
is the mean-square displacement of a single particle in time $t$, in units of $\ell^2$, the two terms being the thermal and the active contributions.
The CGF~\eqref{eq:cgf aoup anneal} determines the statistics of $Q_T$ for
large $\ell$; all its cumulants follow as
$\langle Q_T^n\rangle_c \simeq \ell\,\tilde{\kappa}_T\big(\rho_a+(-1)^n\rho_b\big)/\sqrt{2\pi}$
for $n\geq1$.

In the passive limit $\mathrm{Pe}\to0$, $\tilde{\kappa}_t=\sqrt{2t}$,
which recovers the CGF of independent Brownian
particles~\cite{Derrida_MFT_2009}, while in the opposite limit of large
$\mathrm{Pe}$, $\ell\tilde{\kappa}_t\simeq\ell_p\sqrt{2(t+\mathrm{e}^{-t}-1)}$.
In the CGF, activity enters only through the
prefactor, and the dependence on $(\lambda,\rho_a,\rho_b)$ is that of
passive particles~\cite{Derrida_MFT_2009}. This is specific to the
stationary initial propulsion: for initial propulsion with nonzero mean, the
$\rho_a$ and $\rho_b$ terms acquire different prefactors, and the CGF obeys a fluctuation symmetry
$\mu_{\mathrm{AOUP}}(\lambda)=\mu_{\mathrm{AOUP}}(-\lambda-\tilde{\mathcal{A}}_T)$, whose shift
$\tilde{\mathcal{A}}_T$ depends on time and activity (see End Matter).

AMFT readily accommodates other ensembles of initial states, which in one
dimension affect current fluctuations at all
times~\cite{Derrida_MFT_2009,jangid_2026}.
A conventional setting is to quench the initial state to a typical configuration. The initial state then no longer fluctuates, so $\mathcal{F}[\psi_0]$
drops out of $S_\lambda$ and $\psi_0$ is fixed rather than optimized.
The boundary conditions thus become
\begin{equation}\label{eq: bc_quenched}
    \psi(x,u,0) = \bar\psi(x,u)\,, \qquad \hat\psi(x,u,T) = \lambda\Theta(x)\,,
\end{equation}
where the first is imposed by the quench and the second follows, as
before, from the variational problem~\eqref{eq: optimal_action}. Following standard terminology~\cite{Derrida_MFT_2009}, we refer to this as the quenched setting, as opposed to the annealed setting of Eqs.~\eqref{eq: cgf_path} and~\eqref{eq:cgf aoup anneal}. The problem can be solved similarly~\cite{Supp_Mat}, leading to the CGF
\begin{subequations}\label{eq:mu aoup quench}
\begin{equation}\label{eq: result_AOUP_qq}
        \mu^{\mathrm{qnch}}_{\mathrm{AOUP}}(\lambda) = \frac{\ell\,\kappa_T}{\sqrt{2}}
    \!\!\int_{-\infty}^{\infty}\!\!\!\!\!\!\!\mathrm{d}w\,
   \mathrm{erfc}\Big(\frac{-w}{\xi_T}\Big)
    \Big[\rho_aF_\lambda(w)+\rho_bF_{-\lambda}(w)\Big]\,,
\end{equation}
with $F_\lambda(w) = \log\!\Big[1+\frac{1}{2}\mathrm{erfc}(w)\left(\mathrm{e}^{\lambda}-1\right)\Big]$
   and $\xi_t = \frac{a_t}{\kappa_t}\,$,
where $a_t u$ and $\kappa_t^2$ are the mean and the variance of the displacement of a particle, in units of $\ell$ and $\ell^2$, for a given initial propulsion $u$,
\begin{equation}\label{eq: kappa aT AOUP}
    a_t = \mathrm{Pe}\,\big(1-\mathrm{e}^{-t}\big)\,,
    \qquad
    \kappa_t^2 = \tilde{\kappa}_t^2 - a_t^2\,.
\end{equation}
The CGF gives all cumulants, in particular the variance $\langle Q_T^2\rangle_c=\ell \kappa_T (\rho_a+\rho_b)/\sqrt{4\pi}$. The difference between Eqs.~\eqref{eq:cgf aoup anneal} and~\eqref{eq:mu aoup quench} remains even at long times, showing that the memory of the initial state is never lost.
\end{subequations}

In both settings, the CGFs~(\ref{eq:cgf aoup anneal},\ref{eq:mu aoup quench})
are proportional to $\ell$, which thus sets the
scale of the large-deviation form of the current distribution,
$P(Q_T = q\ell)\simeq \mathrm{e}^{-\ell\phi(q)}$ for large $\ell$,
where $\phi(q)=\max_\lambda[\lambda q-\mu(\lambda)/\ell]$ is the Legendre
transform of the scaled CGF $\mu(\lambda)/\ell$~\cite{TOUCHETTE20091}. The distribution, shown in Fig.~\ref{fig:plots}(a,b), agrees with our rare-event simulations of AOUPs. The large-deviation form does not require the conventional long-time limit~\cite{Derrida_MFT_2009,2023_jose_Current} and therefore holds at all times $T$. The annealed variance $\langle Q_T^2\rangle_c$
grows as $T^{1/2}$ at short times, when thermal diffusion dominates, as
$T$ at intermediate times, when propulsion is ballistic, and again as
$T^{1/2}$ at long times; the quenched variance instead grows as $T^{3/2}$
at intermediate times (Fig.~\ref{fig:plots}, insets). 

Both AOUP CGFs~(\ref{eq:cgf aoup anneal},\ref{eq:mu aoup quench})
coincide with the exact microscopic solution~\cite{jangid_2026},
which benchmarks the AMFT construction. Beyond reproducing these
results, AMFT provides what the microscopic solution does not: the
optimal histories that realize a given fluctuation, and a
hydrodynamic structure that is expected to carry over to interacting particles, as discussed below. The optimal histories encode the correlations that build up when the system is conditioned on an atypical current, a question of growing interest in diffusive
transport~\cite{Grabsch2022,Benichou2021PRL,Derrida2019a}.

Figure~\ref{fig:optimal} shows the optimal evolution of the number density
$\rho(x,t)=\int\mathrm{d}u\,\psi(x,u,t)$ and polarization
$m(x,t)=\int\mathrm{d}u\,u\,\psi(x,u,t)$ yielding $Q_T=\ell q$, obtained from
Eq.~\eqref{eq: EL_aoup} with $\lambda=\phi'(q)$ by ensemble
equivalence~\cite{Derrida2019a}. For uniform initial mean density
($\rho_a=\rho_b$), the average current vanishes, and the profiles show the
most likely way to realize an atypical current. In the
quenched setting, the system starts from the flat typical state;
particles near the origin then develop a net propulsion along the
current, $m>0$, which grows over most of the time window, while density
is gradually transferred from left to right. In the annealed setting,
part of the current is instead supplied by an atypical initial state,
with an excess of particles on the left and a weak rightward
polarization, which mirrors the final profile under
$(x,t)\to(-x,T-t)$. This difference in strategy underlies the different
statistics of the two ensembles. 

\prlsection{RTP} 
For RTPs, the phase-space AMFT construction is analogous and is detailed
in the End Matter. The resulting CGFs have the same structure as those of AOUPs; in the
annealed setting, they differ only in the time-dependent prefactor. The
corresponding distribution $P(Q_T)$ agrees with simulations
(Fig.~\ref{fig:plots}(c,d)), and the CGFs are confirmed independently by an
exact microscopic solution~\cite{Supp_Mat,2020_Banerjee_Current}. As for AOUPs, the annealed
variance grows as $T^{1/2}$, $T$, and $T^{1/2}$ in the three dynamical
regimes, whereas the quenched variance grows as $T^2$ at intermediate
times, faster than the $T^{3/2}$ of AOUPs (Fig.~\ref{fig:plots}(c,d)
insets). Because the RTP velocity takes only two values, the
phase-space description in one dimension is equivalent to a two-field
hydrodynamics of $\rho$ and $m$; this equivalence is lost for continuous propulsion, as in AOUPs, and in higher dimensions, where the phase-space description is needed. 

\prlsection{Discussion} For each model and initial ensemble, AMFT
yields a single CGF valid at all rescaled times $T$, including the persistence regime. This is possible because the large parameter is the thermal length
$\ell=\sqrt{D\tau}$, not the observation time, so $T=s/\tau$ remains
arbitrary; approaches based on the long-time
limit~\cite{2023_jose_Current,2026_touzo_Density} yield a large-deviation form only in the
diffusive regime $T\gg1$. Unlike drift-diffusion or hierarchy-truncated formulations in terms of $\rho$ alone or of $\rho$ and
$m$~\cite{2009_bertin_Hydrodynamic,2015_barre_Motility,2019_partridge_critical,Dinelli_2024,2018_solon_Generalized,Caprini_2018,2023_li_Towards},
AMFT remains accurate at the persistence scale. There, already for an ideal gas of AOUPs, such approximations
overestimate even the mean current, by up to $25\%$ for a hierarchy
truncation and by a factor of about $4.5$ at $T=0.1$ for a drift-diffusion
approximation with the parameters of Fig.~\ref{fig:plots}~\cite{Supp_Mat}.

The ideal-gas result suggests how to coarse-grain the dynamics of
interacting particles. Over the interparticle distance $1/\bar\rho$, the ratio of diffusive to propulsive time is
$\mathrm{Pe}/(\ell\bar\rho)$, so that transport at this scale is
diffusion-dominated for $\ell\bar\rho\gg\mathrm{Pe}$. Within cells large compared to $1/\bar\rho$ but small compared to $\ell$, the particle positions then follow the passive distribution at the local phase-space density, and averaging the Dean--Kawasaki equation~\eqref{eq: DK} over such cells yields a smooth hydrodynamics. For non-interacting particles, the current and the noise covariance are linear in the density, so this average leaves the form of
the equation unchanged, and Eq.~\eqref{eq: FH_AMFT} governs the empirical and the smooth density alike. The hydrodynamic description then enters only through the initial condition, a profile $\psi_0$ smooth on the scale $\ell$.

This reasoning applies directly to the exact hydrodynamics of
one-dimensional active lattice gases with
exclusion~\cite{2018_kourbane-houssene_Exact,2023_agranov_Macroscopic}:
their scaling of rates corresponds precisely to the regime $\ell\bar\rho\gg\mathrm{Pe}$,
reached here with fixed microscopic rates. Their hydrodynamics,
originally written in terms of density and polarization, which
suffice there because the velocity takes only two values, can be rewritten in
phase space in the form~\eqref{eq: FH_AMFT} with~\cite{Supp_Mat}
\begin{equation}
    j_x = -\sum_{v=\pm1} M_{uv}(\psi)\,\partial_x\frac{\delta\mathcal{F}}{\delta\psi(x,v)} + \mathrm{Pe}\,u\,(1-\rho)\,\psi \,,
    \label{eq:swap_F}
\end{equation}
with a mobility matrix
$M_{uv}(\psi) = \psi(x,u)\big[\delta_{u,v} - \psi(x,v)\big]$ and the
free energy $\mathcal{F}$ of the passive two-species exclusion
process. The noise covariance is Eq.~\eqref{eq: noise_x} with
$\psi\,\delta_{uv}\to M_{uv}(\psi)$, so that the fluctuation--dissipation relation
holds in the absence of activity, and activity only adds a drift; $j_u$ and
$\eta_u$ are as for RTPs. This formulation suggests how the
structure extends to continuum particles and to continuous
propulsion, although implementing it remains a challenge~\cite{saha_bottom}.

We have formulated an active macroscopic fluctuation theory for
non-interacting active particles subject to thermal noise, to our
knowledge the first MFT in phase space for active models at
the diffusive scale. Its central idea is a hydrodynamic description in
terms of the phase-space density at the scale set by thermal noise, which
keeps the dynamics local and closed and captures rare fluctuations at all rescaled 
times, including the persistence regime. This suggests a route to a
quantitative hydrodynamics of interacting active matter at finite persistence, without closure of a moment hierarchy. Since the construction relies only on thermal diffusion dominating at the coarse-graining scale, and not on the form of the propulsion dynamics, we expect it to extend to aligning and chiral active particles.

\prlsection{Data availability}
The data that support the findings of this article are available from
the authors upon reasonable request.
\prlsection{Acknowledgments}
We thank Aman Kumbhakar for permission to reproduce numerical simulation data in Fig.~\ref{fig:plots}(a,b) for $T=0.1$. KS, SJ, AP, and TS acknowledge financial support from the Department of Atomic Energy, Government of India, under Project Identification Number RTI-4012.  We thank the Department of Theoretical Physics, TIFR, Mumbai, for providing computational facilities, and Ajay Salve and Kapil Ghadiali for computational support. The authors used Claude (Anthropic) to assist with language editing of the manuscript. All scientific content was produced, verified, and approved by the authors, who take full responsibility for it.\\
\textit{Note added.} While completing this work we learned about a related work \cite{2026_touzo_Density}, which has some overlap with our work. Their formulation takes the observation time as the large parameter and treats RTPs mainly in the absence of thermal noise, whereas ours is a hydrodynamic limit at the diffusive scale set by the thermal noise, which holds at arbitrary observation time and for continuous self-propulsion variables such as in AOUPs.

\bibliography{References}

\par\bigskip
{\centering\large\bfseries End Matter\par}
\medskip

\par\medskip
{\centering\bfseries\itshape Active MFT for RTPs \par}
\smallskip
For RTPs, the phase-space AMFT action takes the form (see SM for details~\cite{Supp_Mat})
\begin{align}\label{eq: action_rtp}
S[\psi,\hat{\psi}]
=&\int_0^T \!\!\!\mathrm{d}t \!\int_{-\infty}^{\infty} \!\! \mathrm{d}x
\!\!\sum_{u=\pm1}\Big\{
\hat{\psi}
\big(
\partial_t\psi
+u\mathrm{Pe}\,\partial_x\psi
\big)\cr
&-\hat{\psi}\partial_x^2\psi
-(\partial_x\hat{\psi})^2\psi
-\big(
\mathrm{e}^{-\partial_u\hat{\psi}}-1
\big)\frac{\psi}{2}
\Big\}\,,
\end{align}
where $\partial_u$ is the discrete derivative introduced below Eq.~\eqref{eq:J det}. The CGF then follows as for AOUPs from Eq.~\eqref{eq: cgf_path}, with
the action~\eqref{eq: action_rtp} and $\int\mathrm{d}u$ replaced by
$\sum_{u=\pm1}$.
The corresponding Euler--Lagrange equations are
\begin{subequations}\label{eq: EL_rtp}\begin{align}
\partial_t\psi
&=\mathcal L\psi
-2\partial_x(\psi\,\partial_x\hat\psi)
-\frac12\partial_u\!\left(
\psi\big(\mathrm{e}^{-\partial_u\hat\psi}-1\big)
\right),\label{eq: rtp_EL_1}
\\
\partial_t\hat\psi
&=-\mathcal L^\dagger\hat\psi
-(\partial_x\hat\psi)^2
-\frac12\big(
\mathrm{e}^{-\partial_u\hat\psi}-1+\partial_u\hat\psi
\big),
\end{align}\end{subequations}
where $\mathcal L=\partial_x^2-\mathrm{Pe}\,u\partial_x-\frac12\partial_u$ and $\mathcal{L}^\dagger$ is its adjoint. 
The boundary conditions are the same as in
Eqs.~(\ref{eq: bc_annealed},\ref{eq: bc_quenched}), with mean initial
density $\bar\psi(x,u)=\bar\rho(x)\bar m(u)$, where $\bar\rho(x)$ is the
domain-wall profile and $\bar m(u)=\tfrac12$, i.e., each particle starts
with $V=+v_0$ or $-v_0$ with equal probability.

Despite their discrete structure, Eqs.~\eqref{eq: EL_rtp} are linearized
by the same canonical transformation as for AOUPs; the explicit solution
is given in the Supplemental Material~\cite{Supp_Mat}. Solving the variational problem~\eqref{eq: optimal_action} with the
action~\eqref{eq: action_rtp} in the annealed setting, we obtain
\begin{subequations}\label{eq: rtp_anneal}\begin{equation}\label{eq: result_rtp_aa}
    \mu_{\mathrm{RTP}}(\lambda) = \ell\,\tilde{\nu}_{T}  \left( \rho_a (\mathrm{e}^{\lambda}-1) + \rho_b (\mathrm{e}^{-\lambda}-1)\right)\,,
\end{equation}
which differs from Eq.~\eqref{eq:cgf aoup anneal} only through the time-dependent pre-factor
\begin{equation}\label{eq: tilde_nu}
    \tilde{\nu}_t = \int_0^\infty \frac{\mathrm{d}k}{\pi k^2}\!\left[1-\frac{b_t(k)}{\omega_k} \mathrm{e}^{-\left(\frac{1}{2}+k^2\right)t}\right]\,,
\end{equation}
\end{subequations}
with $\omega_k =\sqrt{\tfrac{1}{4} -\mathrm{Pe}^2 k^2}$ and $b_t(k)=\omega_k\cosh(\omega_k t)+\tfrac{1}{2}\sinh(\omega_k t)$.  

In the quenched setting, we obtain
\begin{subequations}\label{eq: rtp_quench}
\begin{align}
    \mu^{\rm qnch}_{\mathrm{RTP}}(\lambda) &= \frac{\ell}{2}\!\!\sum_{u=\pm1}\int_{-\infty}^{0}\!\!\!\!\mathrm{d}x\,
    \Big[\rho_a\log\Big\{1+\big(\mathrm{e}^{\lambda}-1\big)g_T(x,u)\Big\}
    \nonumber\\
    &\qquad
    +\rho_b\log\Big\{1+\big(\mathrm{e}^{-\lambda}-1\big)g_T(x,u)\Big\}\Big]\,,
\end{align}
where $g_t(x,u)$, the probability that a particle starting at $x$ with
orientation $u$ is found to the right of the origin at time $t$, is
given by the Fourier integral
\begin{equation}
g_t(x,u) = \frac{1}{2}+\int_{0}^{\infty}\!\mathrm{d}k\,
\frac{\mathrm{e}^{-(\frac{1}{2}+k^2)t}}{\pi k\,\omega_k}
\big(b_t(k)\sin kx + u\,c_t(k,x)\big)\,,
\end{equation}
with $c_t(k,x)=\mathrm{Pe}\,k\,\sinh(\omega_k t)\cos kx$.
\end{subequations}
The corresponding distributions are shown in Fig.~\ref{fig:plots}(c,d).
The same results hold for the non-interacting active lattice gas, whose
AMFT action in the continuum limit is identical to
Eq.~\eqref{eq: action_rtp}~\cite{Supp_Mat}.

\begin{figure*}
    \centering
    \includegraphics[width=0.99\linewidth]{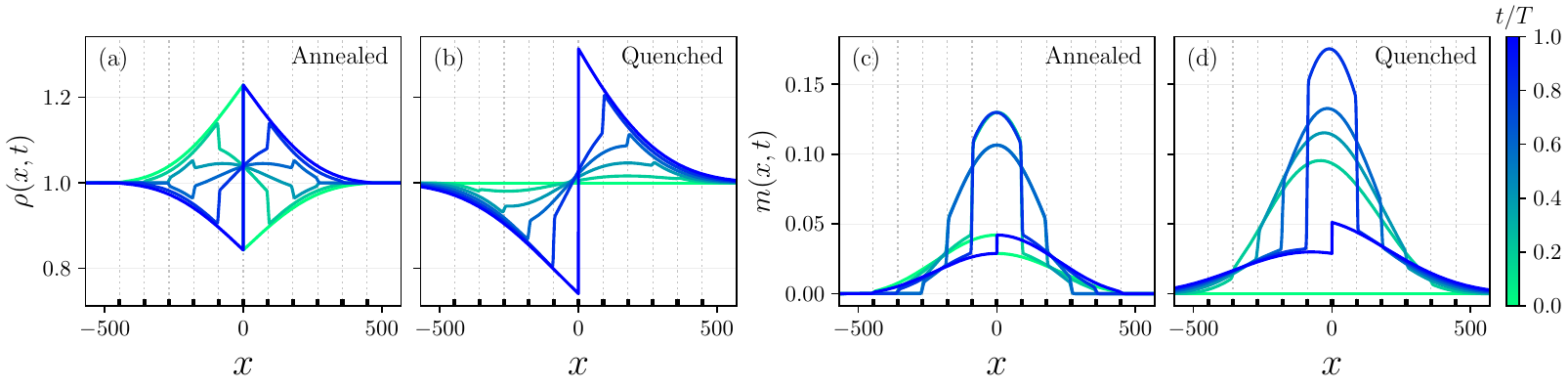}
    \caption{\emph{Optimal profiles for RTPs}, as in Fig.~\ref{fig:optimal}.
    Black ticks on the $x$-axis mark the positions of the fronts, at
    $x=\pm\mathrm{Pe}(T-t)$ and, in the annealed case, also at
    $x=\pm\mathrm{Pe}\,t$. Parameters as in Fig.~\ref{fig:optimal}.}
    \label{fig:RTP_opt}
\end{figure*}

Figure~\ref{fig:RTP_opt} shows the corresponding optimal profiles for
RTPs, obtained from Eqs.~\eqref{eq: EL_rtp} as for AOUPs~\cite{Supp_Mat}.
Their distinctive feature is a set of sharp fronts at
$x=\pm\mathrm{Pe}(T-t)$, the distance an RTP self-propels during the
remaining time $T-t$ without tumbling. In the annealed case, there are also
fronts at $x=\pm\mathrm{Pe}\,t$, which start from the jump at the origin in
the optimal initial profile. These fronts have no passive counterpart.
Thermal diffusion smears them; without it, the fronts are true
discontinuities, as found for the quenched case in Ref.~\cite{2026_touzo_Density}.

\par\medskip
{\centering\bfseries\itshape Biased Initial State and Fluctuation Symmetry\par}
\smallskip
The passive form of the annealed
CGFs~(\ref{eq:cgf aoup anneal},\ref{eq: rtp_anneal}), with activity
entering only through a prefactor, relies on the zero mean of the
initial propulsion. For biased propulsion, the CGF departs
from this form.

For RTPs, let each particle initially move to the right ($u=+1$) with
probability $p$ and to the left ($u=-1$) with probability $1-p$, so that
$\bar m(u)=\tfrac12\big[1+(2p-1)u\big]$, with the same domain-wall density
$\bar\rho(x)$ as before. This changes only $\bar\psi$ in the boundary
conditions~(\ref{eq: bc_annealed},\ref{eq: bc_quenched}), and the
annealed CGF becomes~\cite{Supp_Mat}
\begin{equation}\label{eq:cgf rtp non-stationary}
\mu_{\mathrm{RTP}}(\lambda)
=\ell\left[\rho_a\tilde\nu_T^{+}(\mathrm{e}^{\lambda}-1)
+\rho_b\tilde\nu_T^{-}(\mathrm{e}^{-\lambda}-1)\right],
\end{equation}
where $\tilde\nu_t^{\pm}=\tilde\nu_t\pm\big(p-\tfrac12\big)a_t$, with
$\tilde\nu_t$ given in Eq.~\eqref{eq: tilde_nu} and
$a_t=\mathrm{Pe}\,(1-\mathrm{e}^{-t})$ the mean displacement of a particle
that starts with $u=+1$; $\ell\rho_a\tilde\nu_T^{+}$ and
$\ell\rho_b\tilde\nu_T^{-}$ are the mean numbers of particles crossing the
origin from the left and from the right. Unlike in
Eq.~\eqref{eq: rtp_anneal}, the two density domains now carry different
time-dependent prefactors, so the CGF no longer has the passive form.
It still obeys a fluctuation symmetry of Gallavotti--Cohen
type~\cite{Evans1993PRL,Gallavotti1995PRL},
\begin{equation}
    \mu_{\rm RTP}(\lambda) = \mu_{\rm RTP}(-\lambda-\mathcal{A}_T)\,,
    \qquad
    \mathcal{A}_T = \log\frac{\rho_a\tilde\nu_T^{+}}{\rho_b\tilde\nu_T^{-}}\,,
\end{equation}
but whereas for stationary initial propulsion ($p=\tfrac12$), as for
passive particles, the shift is the constant $\log(\rho_a/\rho_b)$, here
it depends on time and activity.

For AOUPs, we take a shifted Maxwellian initial velocity distribution,
$\bar m(u)=\mathrm{e}^{-(u-\bar u)^2/2}/\sqrt{2\pi}$. The annealed CGF
becomes
\begin{equation}\label{eq:mrtp asym}
\mu_{\mathrm{AOUP}}(\lambda)
=\ell\left[\rho_a\kappa_T^{+}(\mathrm{e}^{\lambda}-1)
+\rho_b\kappa_T^{-}(\mathrm{e}^{-\lambda}-1)\right],
\end{equation}
with
\begin{equation}
\kappa_t^{\pm}=\frac{\tilde\kappa_t}{\sqrt{2\pi}}\,
\mathrm{e}^{-\bar u^2a_t^2/2\tilde\kappa_t^2}
+\frac{\bar u\,a_t}{2}\left[\operatorname{erf}\!\left(
\frac{\bar u\,a_t}{\sqrt2\,\tilde\kappa_t}\right)\pm1\right],
\end{equation}
so that, as for RTPs, $\ell\rho_a\kappa_T^{+}$ and $\ell\rho_b\kappa_T^{-}$
are the mean numbers of particles crossing the origin from the left and
from the right; for $\bar u=0$, Eq.~\eqref{eq:cgf aoup anneal} is
recovered. The CGF obeys the same symmetry,
$\mu_{\rm AOUP}(\lambda)=\mu_{\rm AOUP}(-\lambda-\tilde{\mathcal{A}}_T)$,
with the time- and activity-dependent shift
$\tilde{\mathcal{A}}_T=\log\big(\rho_a\kappa_T^{+}/\rho_b\kappa_T^{-}\big)$.

\par\medskip
{\centering\bfseries\itshape Importance Sampling \par}
\smallskip

\textit{Simulation algorithm.}
The time-integrated current is $Q_s=R_s-L_s$, where $R_s$ ($L_s$) is the
number of particles that start at $x_0\le0$ ($x_0>0$) and are found at
$x>0$ ($x\le0$) at time $s$. Equivalently, $Q_s=\sum_jI_j(s)$, where a
particle starting on the left contributes $I_j=+1$ with probability
$p_j^+$, a particle starting on the right contributes $I_j=-1$ with
probability $p_j^-$, and $I_j=0$ otherwise, with
\begin{equation}
\begin{aligned}
p_j^+&=\int_0^\infty\mathrm{d}x\,G_s(x|x_{0,j},V_{0,j}), && x_{0,j}\le0,\\
p_j^-&=\int_{-\infty}^0\mathrm{d}x\,G_s(x|x_{0,j},V_{0,j}), && x_{0,j}>0.
\end{aligned}
\label{eq:EM_p}
\end{equation}
Here $G_s(x|x_0,V_0)$ is the single-particle propagator from initial
position $x_0$ and propulsion $V_0$ (a velocity for AOUPs, an orientation
$\pm v_0$ for RTPs). Since the particles are non-interacting, the $I_j$
are independent, so $Q_s$ can be sampled directly from these
probabilities, without simulating trajectories.

\textit{Importance sampling.}
Direct sampling cannot reach the far tails of $P(Q_s)$, so we use
importance sampling~\cite{2004_hartmann_new,2020_Banerjee_Current,2023_Bello_Current}.
We bias each particle's contribution with a parameter $\beta$, replacing
$p_j^\pm$ by
\begin{equation}
p_j^{\pm,\beta}=\frac{p_j^{\pm}\mathrm{e}^{\pm\beta}}{z_j},
\qquad z_j=1+p_j^+(\mathrm{e}^{\beta}-1)+p_j^-(\mathrm{e}^{-\beta}-1),
\label{eq:EM_tilt}
\end{equation}
where $z_j$ ensures normalization. The biased distribution $P_\beta(Q_s)$
is related exactly to the original one by
\begin{equation}
P(Q_s)=Z\,\mathrm{e}^{-\beta Q_s}P_\beta(Q_s),\qquad Z=\prod_jz_j.
\label{eq:EM_reweight}
\end{equation}
Positive (negative) $\beta$ shifts the sampling towards large positive
(negative) $Q_s$. We draw $10^4$ samples for each of a set of $\beta$
values covering the range of $Q_s$, and for each value of $Q_s$ we use
the $\beta$ that samples it most often.

\textit{Initial conditions.}
To mimic the infinite line, we place $N$ particles in $[-L,L]$, with $L$
much larger than the distance a particle travels during the time $s$, so
that particles beyond this range do not contribute to $Q_s$. In the
annealed case, each particle is placed independently to the left of the
origin with probability $\rho_a/(\rho_a+\rho_b)$ and to the right
otherwise, at a uniformly random position within that half, with
$N=(\rho_a+\rho_b)L$; its initial propulsion $V_0$ is drawn from the
stationary distribution $p(V_0)$. All particles are then statistically
equivalent, with probabilities given by Eq.~\eqref{eq:EM_p} averaged over
$x_0$ and $V_0$.

In the quenched case, the particles sit at the fixed positions
$x_{0,j}=-(j-\tfrac12)/\rho_a$ to the left of the origin and
$x_{0,j}=(j-\tfrac12)/\rho_b$ to its right, $j=1,2,\dots$, and their
initial propulsions are fixed to typical values of $p(V_0)$. For RTPs,
the orientations $V_0=\pm v_0$ alternate from one particle to the next.
For AOUPs, $V_0$ is continuous, and the quenched CGF requires the full
average over $p(V_0)$ at every position. We therefore place $M$ particles
at each position, with velocities $V_{0,k}$ given by
$C(V_{0,k})=k/(M+1)$, $k=1,\dots,M$, where $C$ is the cumulative
distribution of $p(V_0)$; these quantiles sample $p(V_0)$ evenly. The
total current $Q_{\rm grid}$ of these $NM$ particles then has $M$ times
the quenched CGF, so that its reweighted histogram gives
\begin{equation}
P(Q_s)\simeq\big[P(Q_{\rm grid}=MQ_s)\big]^{1/M}.
\label{eq:EM_quenched}
\end{equation}
Since this relation holds only up to normalization, we normalize the
resulting weights $w(Q_s)$ by $\sum_q w(q)$. 
At $T=0.1$, the sum runs
directly over the sampled integer currents; at $T=10$, we interpolate
$\log w(q)$ between sampled currents and exponentiate at each
intervening integer.

\textit{Parameters.} Model parameters are as in Fig.~\ref{fig:plots},
with $s=10$ and $1000$ ($T=0.1$ and $10$). In the annealed case,
$L=10^4$ and $N=2\times10^4$ for both models and times. In the quenched
case, $L=200$ and $N=400$ at $s=10$, with $M=400$ for AOUPs; at $s=1000$,
$L=2100$ and $N=4200$ for RTPs, and $L=5000$, $N=10^4$ and $M=200$ for
AOUPs. Finite-size effects appear in the far tails of the annealed
distributions.

\end{document}


\title{Supplemental Material: Current Fluctuations in Active Ideal Gases from Phase-Space Hydrodynamics}

\author{Kapil Sharma~\orcidlink{0009-0005-9232-9616}}
\thanks{These authors contributed equally to this work.}
\affiliation{Department of Theoretical Physics, Tata Institute of Fundamental Research, Homi Bhabha Road, Mumbai 400005, India.}
\author{Sandeep Jangid~\orcidlink{0009-0002-3606-2580}}
\thanks{These authors contributed equally to this work.}
\affiliation{Department of Theoretical Physics, Tata Institute of Fundamental Research, Homi Bhabha Road, Mumbai 400005, India.}
\author{Anweshika Pattanayak} 
\affiliation{Department of Theoretical Physics, Tata Institute of Fundamental Research, Homi Bhabha Road, Mumbai 400005, India.}
\author{Thibaut Arnoulx de Pirey}
\affiliation{ Institut de Physique Théorique, CEA Saclay and CNRS (UMR 3681), Gif-sur-Yvette, 91190, France.}
\author{Juliane Klamser}
\affiliation{Laboratoire Charles Coulomb (L2C), Université de Montpellier and CNRS (UMR 5221), 34095 Montpellier, France.}
\author{Tridib Sadhu~\orcidlink{0000-0003-0390-6257}} 
\affiliation{Department of Theoretical Physics, Tata Institute of Fundamental Research, Homi Bhabha Road, Mumbai 400005, India.}

\date{December 31, 2026}

\begin{abstract}
In this Supplement, we provide details complementing the \emph{Letter}. We use the Dean-Kawasaki formalism to obtain the fluctuating hydrodynamics of the phase space densities of an ideal gas of active Ornstein--Uhlenbeck particles (AOUPs) and run-and-tumble particles (RTPs). We then provide details of the calculation of the current statistics within the active macroscopic fluctuation theory for both models. As an independent check, we reproduce the current statistics of RTPs from an exact microscopic solution. We also present the fluctuating hydrodynamics of an ideal gas of active Brownian particles and of a non-interacting active lattice gas, and rewrite the known hydrodynamics of active lattice gases with exclusion interactions in phase space. Towards the end, we complement our discussion on the phase space hydrodynamics by showing how the alternate approaches to the active matter hydrodynamics, namely truncation of the hierarchy and the drift--diffusion approximation, exhibit quantitative discrepancies from the exact current statistics.
\end{abstract}

\maketitle

\tableofcontents

\section{Hydrodynamics for non-interacting AOUPs}

We consider an ideal gas of AOUPs on a one dimensional line. Each AOUP's position follows the Langevin equation
\begin{equation}\label{eq:Gen_langevian}
    \dot{X}_i = V_i  + \sqrt{2D} \, \xi_i\,,
\end{equation}
where $D$ is thermal diffusivity, $\xi_i $ is a Gaussian white noise with zero mean and unit covariance $\langle {\xi}_i(s) {\xi}_j(s') \rangle = \delta_{i j} \delta(s-s')$, and $V_i$ is the self-propelled velocity of particle $i$ following an Ornstein--Uhlenbeck process
\begin{equation}\label{eq: V_dynamics_aoup}
    \tau \dot{V}_i = - V_i +\sqrt{2 \tau v_0^2 } \, \chi_i\,,
\end{equation}
where $\tau$ is the persistence time, $v_0$ is the typical velocity and  $\chi_i$ is a Gaussian white noise with zero mean and covariance $\langle \chi_i(s) \chi_j(s') \rangle = \delta_{i j} \delta(s-s')$. The noise $\chi_i$ is independent from the noise $\xi_i$. 

The state of the system at a microscopic time $s$ is represented in terms of the empirical phase space density
\begin{equation}
    \Psi(X, V, s) = \sum_i \delta\left(X-X_i(s)\right)\delta\left(V - V_i(s)\right)\,,
\end{equation}
whose microscopic evolution can be described via the Dean-Kawasaki formalism \cite{1996_Dean_Langevin, 2025_illien_Dean, Benichou_inter_2025}, originally introduced for passive systems and later extended to active ones such as AOUPs~\cite{2021_martin_Statistical} and Active Brownian Particles~\cite{solon2015pressure2}. For AOUPs, the derivation follows a standard route, which we repeat for completeness. Let $\Psi_i(X,V,s)=\delta(X-X_i(s))\delta(V-V_i(s))$ be a one-particle density. Using Itô's formula yields
\begin{equation}
    \partial_s \Psi_i = -\partial_X(V\Psi_i)
+\frac{1}{\tau}\partial_V(V\Psi_i)+D\,\partial_X^2\Psi_i
+\frac{v_0^2}{\tau}\partial_V^2\Psi_i-\sqrt{2D}\,\xi_i(s)\,\partial_X\Psi_i
-v_0 \sqrt{\frac{2}{\tau}}\,
\chi_i(s)\,\partial_V\Psi_i\,.
\end{equation}
Summing over $i$ gives the evolution of the empirical phase space density $\Psi = \sum_i \Psi_i$
\begin{equation}
\partial_s\Psi=
-\partial_X(V\Psi)
+\frac{1}{\tau}\partial_V(V\Psi)
+D\,\partial_X^2\Psi
+\frac{v_0^2}{\tau}\partial_V^2\Psi-\sqrt{2D}\,\partial_X\left(\sum_i\Psi_i\xi_i\right)
-v_0 \sqrt{\frac{2}{\tau}}\,
\partial_V\left(\sum_i\Psi_i\chi_i\right)\,.
\end{equation}
The above equation can equivalently be written~\cite{1996_Dean_Langevin} in the form
\begin{equation}
\partial_s \Psi =
-\partial_X(V \Psi)
+\frac{1}{\tau}\partial_V(V \Psi)
+D\,\partial_X^2 \Psi
+\frac{v_0^2}{\tau}\partial_V^2 \Psi -\sqrt{2D}\,\partial_X\!\,\xi_X
-v_0 \sqrt{\frac{2}{\tau}}\,
\partial_V\!\,\xi_V\,,
\end{equation}
where \(\xi_X\) and \(\xi_V\) are independent Gaussian white-noise fields with zero mean and covariance 
\[
\langle\xi_a(X,V,s)\xi_b(X',V',s')\rangle
=\Psi\left(X, V,s \right)
\delta_{ab}\,\delta(X-X')\,\delta(V-V')\,\delta(s-s'),
\qquad a,b\in\{X,V\}.
\]

We seek a coarse-grained description on hydrodynamic length and time scales, $\left(\tfrac{X}{\ell},\frac{V}{{v_0}},\tfrac{s}{\tau}\right)=(x,u,t)$.  Scaling the coordinates $\psi(x,u,t) = v_0 \Psi(x \ell, u  v_0,  t \tau)$ leads to 
\begin{equation}
\partial_t\psi=
-\mathrm{Pe}\,\partial_x(u\psi)
+\partial_u(u\psi)
+\partial_x^2\psi+\partial_u^2\psi-\partial_x\eta_x-\partial_u\eta_u,
\end{equation}
with ${\rm Pe} = \frac{v_0\tau}{\ell}$. This can be equivalently written as
\begin{subequations}\label{eq:fhd aoup}\begin{align}\label{eq: FH_aoup}
    \partial_t\psi
=-\boldsymbol{\nabla}\cdot\left(\boldsymbol j\left[ \psi(x,u,t)\right]+\boldsymbol{\eta}(x,u,t)\right)\, ,
\end{align}
with the deterministic current
\begin{equation}
\boldsymbol j =
\begin{pmatrix}
\mathrm{Pe}\,u\psi-\partial_x\psi\\
-u\psi-\partial_u\psi
\end{pmatrix},
\qquad {\rm with}\quad
\boldsymbol{\nabla}=(\partial_x,\partial_u),
\qquad {\rm and} \quad
\boldsymbol{\eta}=
\begin{pmatrix}
\eta_x\\
\eta_u
\end{pmatrix}\,,
\end{equation}
where noise statistics have zero mean and covariance
\begin{equation}\label{eq:noises_aoup}
\langle\eta_a(x,u,t)\eta_b(x',u',t')\rangle
=\frac{2\psi(x,u,t)}{\ell}\,
\delta_{ab}\delta(x-x')\delta(u-u')\delta(t-t'), \qquad a,b\in\{x,u\}\,.
\end{equation}\end{subequations}

For non-interacting particles, Eq.~\eqref{eq:fhd aoup} is an exact rescaling of the Dean--Kawasaki equation. It constitutes a hydrodynamic description when applied to densities smooth on the scale $\ell$, which enters through the initial condition (see the \emph{Letter} and Sec.~\ref{sec:initial}).

\section{Active macroscopic fluctuation theory for AOUPs}

Here, we show how the fluctuating hydrodynamics \eqref{eq: FH_aoup} can be cast in a path integral form for the transition probability $\mathcal{P}$ in Eq.~(8) of the \textit{Letter}. This follows the approach for diffusive systems~\cite{2015_Bertini_Macroscopic}, but here for the phase space density. A similar phase space formalism has been done earlier for a passive system of ballistic hard rods \cite{2025_kethepalli_Ballistic}. 

An evolution trajectory going from an initial phase space density $\psi_0$ at $t=0$ to $\psi_T$ at $t=T$ can be written as a path integral via enforcing the stochastic equation~\eqref{eq: FH_aoup} at every phase-space-time point by delta functions
\begin{equation}
    \mathcal{P}\left( \psi_0 \rightarrow \psi_T\right)= \int_{\psi_0}^{\psi_T}\mathcal{D}[\psi]\left\langle \prod_{x,u,t}\delta \left\{\partial_t\psi +\boldsymbol{\nabla} \cdot\left({\boldsymbol{j}}[\psi] +\boldsymbol{\eta}\right) \right\}\right\rangle_{\boldsymbol{\eta}},
\end{equation}
where the average is taken over all the noise realizations that take the density from $\psi_0$ to $\psi_T$. The delta function can be replaced by using an integral representation via introducing conjugate field $\hat{\psi}$ as $\delta(\phi) = \frac{1}{2 \pi i} \int_{-i \infty}^{i \infty} \mathrm{d}\hat{\psi} \mathrm{e}^{- \phi \hat{\psi} }$, yielding
\begin{align}
\mathcal{P}&=\int_{\psi_0}^{\psi_T}\mathcal{D}[\psi, \hat{\psi}] \, \mathrm{e}^{-\int  \mathrm{d}t \, \mathrm{d}u \, \mathrm{d}x \, \left(\hat{\psi}\partial_t \psi+\hat{\psi}\boldsymbol{\nabla}\cdot{\boldsymbol{j}}[\psi]\right)} \left\langle\ee^{\int  \mathrm{d}t \, \mathrm{d}u \, \mathrm{d}x \, \left( \eta_x \partial_x \hat{\psi} + \eta_u \partial_u \hat{\psi}\right)}\right\rangle_{\boldsymbol{\eta}}\,.
\end{align}
Averaging over the Gaussian noises and rescaling ${\hat{\psi}}\rightarrow \ell \hat{\psi}$ leads to
\begin{subequations}
\begin{equation}
    \mathcal{P} = \int_{\psi_0}^{\psi_T} \mathcal{D}[\psi, \hat{\psi}] \,\mathrm{e}^{-\ell S[\psi, \hat{\psi}]},
\end{equation}
where the path action is given as 
\begin{equation}
    S[\psi, \hat{\psi}] \!=  \!\!\int_{0}^{T} \!\!\mathrm{d}t \!\! \int_{-\infty}^{\infty}\! \mathrm{d}u \!\!\int_{-\infty}^{\infty}\!\!\mathrm{d}x \big( \hat{\psi}\partial_t \psi+\hat{\psi}\boldsymbol{\nabla} \!\cdot \!\boldsymbol{j}[\psi] -\psi(\partial_x\hat\psi)^2- \psi(\partial_u\hat\psi)^2 \big) \,.
\end{equation}
\end{subequations}
Using the path probabilities, the distribution or the cumulant generating function of any observable defined over the trajectory can be obtained. This prescribes the macroscopic fluctuation theory for computing the CGF of any observable that we here call AMFT. For the time-integrated current $Q_T$, its cumulant generating function is defined as
\begin{align}\label{eq:CGF_def}
    \mu(\lambda) = \log\overline{\left< \mathrm{e}^{\lambda Q_T}\right>}
\end{align}
where angular brackets denote the average over evolution histories, and the overline denotes the average over the initial conditions. We write
\begin{equation}
    \overline{{\left<\mathrm{e}^{\lambda Q_T}\right>}} = \int \mathcal{D}\psi_0 \, \mathcal{D}\psi_T\, P[\psi_0] \mathcal{P}(\psi_0\to\psi_T) \mathrm{e}^{\lambda Q_T}\,,
    \label{eq: explicit CGF}
\end{equation}
with the probability of the initial state $P[\psi_0]$ having a large deviation form
\begin{equation}
    \mathcal{P}_0 \equiv P[\psi(x,u,0)=\psi_{0}]\simeq \mathrm{e}^{-\ell \mathcal{F}[\psi_{0}]}\,.
\end{equation}
where $\mathcal{F}$ corresponds to 
\begin{align}
    \mathcal{F}[\psi(x,u,0)] =  \int_{-\infty}^{\infty}\mathrm{d}x \int_{-\infty}^{\infty}\mathrm{d}u[f(\psi)-f(\bar{\psi})-f'(\bar{\psi})(\psi-\bar{\psi})]
\end{align}
with free energy $f(r)=r \log r -r$ and $\bar{\psi}(x,u)$ is the initial mean phase-space density, see Sec.~\ref{sec:initial}. 

In our discussion for AOUPs, the initial propulsion variables are drawn independently from the stationary Maxwellian distribution $P(V)=\mathrm{exp}\left(-V^2/(2 v_0^2)\right)/\sqrt{2\pi v_0^2}$. Therefore, the mean phase-space density is given by
\begin{equation}
\overline{\Psi}(X,V)
=\left\langle\sum_i\delta(X-X_i)\delta(V-V_i)\right\rangle=\rho_0(X)m_0(V),
\end{equation}
where the factorization follows from the independent sampling of positions and propulsion variables; and \(\rho_0(X)\) denotes the mean spatial density. Assuming a piecewise smooth initial distribution over scale $\ell$, $\rho_0(X) = \bar{\rho}(X/\ell)$ leads to $\bar\psi(x,u)=\bar{\rho}(x)\bar m(u)$, with $\bar m(u)={\rm exp}\left(-u^2/2\right)/\sqrt{2\pi}$. In the following, we take $\bar{\rho}(x)=\rho_a\Theta(-x)+\rho_b \Theta(x)$. 

We therefore obtain
\begin{align}
    \langle \mathrm{e}^{\lambda Q_T} \rangle \sim \int D[\psi, \hat{\psi}] \, \mathrm{e}^{-\ell S_\lambda [\psi, \hat{\psi}]} \,,
\end{align}
where
\begin{align}
    S_{\lambda}[\psi, \hat{\psi}] = \mathcal{F}[\psi_0] -\lambda Q_T/\ell + \int_{-\infty}^{\infty} \mathrm{d}u \int_{-\infty}^{\infty} \mathrm{d}x \int_{0}^{T} \mathrm{d}t\big( \hat{\psi}\partial_t \psi+\hat{\psi}\boldsymbol{\nabla} \!\cdot \!\boldsymbol{j}[\psi] -\psi(\partial_x\hat\psi)^2- \psi(\partial_u\hat\psi)^2 \big) \,,
\end{align}
and 
\begin{align}
    Q_T =\ell  \int_{0}^{\infty} \mathrm{d}x \int_{-\infty}^{\infty} \mathrm{d}u \left( \psi(x, u, T)-\psi(x, u, 0) \right) \,.
\end{align}
For large $\ell$, the path integral is dominated by its saddle point, leading to 
\begin{align}\label{eq: aoup_cgf_var}
    \mu_{\rm AOUP}(\lambda) \simeq-\ell\, S_\lambda [\psi, \hat{\psi}]\big|_{\rm saddle}.
\end{align}
Note that, in general, the initial and final densities are not fixed and themselves are the object of optimization that results in the temporal boundary conditions. Introducing the variations $\psi \to \psi + \delta\psi$ and $\hat{\psi} \to \hat{\psi} + \delta\hat{\psi}$ in $\psi$ and $\hat{\psi}$, we obtain
\begin{align}
\delta S_\lambda={}&
\int_0^T \mathrm{d}t \, \int_{-\infty}^{\infty} \mathrm{d}x \, \int_{-\infty}^{\infty} \mathrm{d}u \,\delta\hat\psi\,
\Big[
\partial_t\psi+
\boldsymbol{\nabla}\cdot\big(\boldsymbol j[\psi]+2\psi\boldsymbol{\nabla}\hat\psi\big)
\Big]\nonumber
\\
&-\int_0^T \mathrm{d}t \, \int_{-\infty}^{\infty} \mathrm{d}x \, \int_{-\infty}^{\infty}\mathrm{d}u\, \delta\psi\,
\Big[
\partial_t\hat\psi+\boldsymbol{\nabla}^2\hat\psi
+\mathrm{Pe}\,u\,\partial_x\hat\psi
-u\,\partial_u\hat\psi
+\boldsymbol{\nabla}\hat\psi \cdot \boldsymbol{\nabla}\hat\psi
\Big]\nonumber
\\
&+\int_{-\infty}^{\infty} dx\,\int_{-\infty}^{\infty}du\,
\big[\hat\psi_T-\lambda\Theta(x)\big]\delta\psi_T + \int_{-\infty}^{\infty} dx\,\int_{-\infty}^{\infty}du\,
\left[
\frac{\delta\mathcal F}{\delta\psi_0}
-\hat\psi_0+\lambda\Theta(x)
\right]\delta\psi_0.
\end{align}
with the deterministic current $\boldsymbol{j}[\psi]$ in \eqref{eq: FH_aoup}. Setting the factors of $\delta\psi$ and $\delta\hat{\psi}$ to zero gives the Euler-Lagrange equations, with the factors of $\delta \psi_0$ and $\delta\psi_T$ giving the temporal boundary conditions. We get
\begin{subequations}\label{eq: EL_aoup}\begin{align}
    \partial_t \psi &= \mathcal{L}\psi - 2 \partial_x \left( \psi \partial_x \hat{\psi} \right) - 2 \partial_u \left( \psi \partial_u \hat{\psi} \right)\label{eq: EL_1}\,,\\
    \partial_t \hat{\psi}&= -\mathcal{L}^\dagger\hat\psi -\left( \partial_x \hat{\psi}\right)^2-\left( \partial_u \hat{\psi}\right)^2\,,\label{eq: EL_2} 
\end{align}\end{subequations}
where $\mathcal{L} = \partial_x^2  +\partial_u^2  - \mathrm{Pe} \, u \, \partial_x  + u\partial_u+1$, its adjoint  $\mathcal{L}^\dagger = \partial_x^2 + \partial_u^2 + \mathrm{Pe} u \partial_x - u\partial_u $, and together with
\begin{align}
\hat\psi(x,u,T)
&=\lambda\Theta(x)\label{eq: aoup_fin_bc}
\\[4pt]
\hat\psi(x,u,0)
&=\lambda\Theta(x)
+\frac{\delta\mathcal F[\psi_0]}{\delta\psi_0}=\lambda \Theta(x)+\log\frac{\psi(x,u,0)}{\bar{\psi}(x,u)}
\qquad \text{with} \quad\psi_0=\psi(x,u,0).\label{eq: aoup_ini_bc}
\end{align}
These boundary conditions, where the initial state is fluctuating, are referred to as annealed. The Euler-Lagrange equations can be further used to simplify the optimal action,
\begin{align}
    S_{\lambda, \text{opt}}[\psi, \hat{\psi}] = \mathcal{F}[\psi_0] -\lambda Q_T/\ell+ \int_0^T  \mathrm{d}t\int_{-\infty}^{\infty} \mathrm{d}u \int_{-\infty}^{\infty} \mathrm{d}x \bigg(
    \psi \left(\partial_x \hat{\psi}\right)^2 +\psi \left(\partial_u \hat{\psi}\right)^2 \bigg),
\end{align}
which is further simplified by using the following identity, obtained from the Euler-Lagrange equations
\begin{align}
\partial_t(\psi\hat\psi)
={}&\psi|\boldsymbol{\nabla}\hat\psi|^2-\boldsymbol{\nabla}\cdot\left[
\hat\psi\big(\boldsymbol j[\psi]+2\psi\boldsymbol{\nabla}\hat\psi\big)
+\psi\boldsymbol{\nabla}\hat\psi\,
\right].
\end{align}
After simple algebra we get the optimal action
\begin{align}\label{eq: aoup_action_reduced}
    S_{\lambda,\text{opt}}[\psi, \hat{\psi}] = \mathcal{F}[\psi_0] -\lambda Q_T/\ell + \int_{-\infty}^{\infty} \mathrm{d}u \int_{-\infty}^{\infty} \mathrm{d}x \left(
    \psi (x,u,T) \hat{\psi}(x,u,T) -\psi (x,u,0) \hat{\psi}(x,u,0) \right)
\end{align}

\subsection{Annealed initial setting}
For the annealed boundary condition \eqref{eq: aoup_ini_bc}, the action \eqref{eq: aoup_action_reduced} becomes 
\begin{align}
    S_{\lambda, \rm opt}[\psi, \hat{\psi}] =\int_{-\infty}^{\infty} \mathrm{d}u \int_{-\infty}^{\infty} \mathrm{d}x \left(
    \bar{\psi} (x,u)-\psi(x,u,0)\right).
\end{align}
Note, the action reduces completely in terms of the initial density profile, which is to be obtained by the Euler-Lagrange equations. These can be solved by linearizing via the canonical transformation \cite{Derrida_MFT_2009}
\begin{align}\label{eq:app 39}
    \phi = \psi \mathrm{e}^{-\hat{\psi}} \qquad \text{and} 
    \qquad \hat{\phi} = \mathrm{e}^{\hat{\psi}}.
\end{align}
In terms of the new variables the Euler–Lagrange equations \eqref{eq: EL_aoup} become
\begin{equation}
\partial_t\phi=\mathcal L\phi \qquad \text{and} \qquad
\partial_t\hat\phi=-\mathcal L^\dagger\hat\phi
\end{equation}
with the annealed boundary conditions
\begin{align}
\phi(x,u,0)=\bar\rho(x)\bar m(u)e^{-\lambda\Theta(x)}
\quad \text{and} \quad
\hat\phi(x,u,T)=e^{\lambda\Theta(x)}.
\end{align}
The transformed annealed optimal action reads as
\begin{align}
    S_{\lambda, \rm opt}[\psi, \hat{\psi}]
=\int_{-\infty}^{\infty} dx\,\bar\rho(x)
\left[
1-e^{-\lambda\Theta(x)}
\int_{-\infty}^{\infty} du\,\bar m(u)\hat\phi(x,u,0)
\right].
\end{align}
This gives the annealed current CGF \eqref{eq: aoup_cgf_var},
\begin{align}\label{eq:app 43}
    \mu_{\rm AOUP}(\lambda)=-\ell S_{\lambda, \rm opt}[\psi, \hat{\psi}]
=\ell\int_{-\infty}^{\infty} dx\,\bar\rho(x)
\left[e^{-\lambda\Theta(x)}
\int_{-\infty}^{\infty} du\,\bar m(u)\hat\phi(x,u,0)-1\right],
\end{align}
which depends only on the conjugate density $\hat{\phi}$. It therefore suffices to solve the backward equation \(\partial_t\hat\phi=-\mathcal L^\dagger\hat\phi\) with its boundary condition \(\hat\phi(x,u,T)=e^{\lambda\Theta(x)}\). The solution is
\begin{align}\label{eq: aoup_hatphi_sol}
    \hat\phi(x,u,t)
=1+\frac{e^\lambda-1}{2}
\operatorname{erfc}\!\left[
-\frac{x+a_{T-t}u}{2\sqrt{B_{T-t}}}
\right]
\end{align}
where $a_t=\mathrm{Pe}(1-e^{-t})$ and $B_t=t+\mathrm{Pe}^2\left(
t-2(1-e^{-t})+\frac{1-e^{-2t}}2\right)$.
The integral over $u$ in Eq.~\eqref{eq:app 43} gives
\begin{align}
    \int_{-\infty}^{\infty}du\,\bar m(u)\hat\phi(x,u,0)
=1+\frac{e^\lambda-1}{2}
\operatorname{erfc}\!\left(-\frac{x}{\sqrt{2}\tilde{\kappa}_T}\right),
\qquad
\tilde{\kappa}_t^2=2 B_t+a_t^2
=2\left(t+\mathrm{Pe}^2(t-1+e^{-t})\right)
\end{align}
For \(\bar\rho(x)=\rho_a\Theta(-x)+\rho_b\Theta(x)\), substituting and integrating over \(x\) finally yields
\begin{align}
    \mu_{\rm AOUP}(\lambda)
=\ell \frac{\tilde{\kappa}_T}{\sqrt{2\pi}}\,
\left(\rho_a(e^\lambda-1)+\rho_b(e^{-\lambda}-1)\right).
\end{align}
which is quoted in Eq.~(15a) of the \emph{Letter}.

Solving the forward field equation
\begin{equation}
    \phi(x,u,t)=
\frac{\bar m(u)}{2}
\left[
\rho_a\operatorname{erfc}\!\left(
\frac{x-a_tu}{2\sqrt{B_t}}
\right)
+\rho_b e^{-\lambda}\operatorname{erfc}\!\left(
-\frac{x-a_tu}{2\sqrt{B_t}}
\right)
\right]
\end{equation}
and combining both solutions in \eqref{eq:app 39} give the corresponding optimal phase space density
\begin{equation}
    \psi(x,u,t)
=
\frac{\bar m(u)}{2}
\left[
1+\frac{e^\lambda-1}{2}
\operatorname{erfc}\!\left(
-\frac{x+a_{T-t}u}{2\sqrt{B_{T-t}}}
\right)
\right]
\left[
\rho_a\operatorname{erfc}\!\left(
\frac{x-a_tu}{2\sqrt{B_t}}
\right)
+\rho_b e^{-\lambda}\operatorname{erfc}\!\left(
-\frac{x-a_tu}{2\sqrt{B_t}}
\right)
\right].
\end{equation}
This explicit solution is used for plotting the optimal profiles in Fig.~2 of the \emph{Letter}.

\subsubsection{Non-stationary initial propulsion}\label{subsec:aoup_nonstat}
Equation~\eqref{eq:app 43} holds for any initial propulsion distribution $\bar m(u)$, because the backward field $\hat\phi$ in Eq.~\eqref{eq: aoup_hatphi_sol} does not depend on $\bar m(u)$. For the shifted Maxwellian $\bar m(u)=\mathrm{e}^{-(u-\bar u)^2/2}/\sqrt{2\pi}$, the variable $x+a_Tu$ is Gaussian with mean $x+\bar u a_T$ and variance $2B_T+a_T^2=\tilde\kappa_T^2$, so that
\begin{equation}
    \int_{-\infty}^{\infty}\mathrm{d}u\,\bar m(u)\hat\phi(x,u,0)
    =1+\frac{\mathrm{e}^\lambda-1}{2}\operatorname{erfc}\!\left(-\frac{x+\bar u a_T}{\sqrt2\,\tilde\kappa_T}\right).
\end{equation}
Inserting this into Eq.~\eqref{eq:app 43} with the domain-wall profile $\bar\rho(x)$ gives
\begin{equation}
    \mu_{\rm AOUP}(\lambda)=\ell\left[\rho_a(\mathrm{e}^{\lambda}-1)\int_{-\infty}^{0}\!\mathrm{d}x\,\frac12\operatorname{erfc}\!\left(-\frac{x+\bar u a_T}{\sqrt2\,\tilde\kappa_T}\right)
    +\rho_b(\mathrm{e}^{-\lambda}-1)\int_{0}^{\infty}\!\mathrm{d}x\,\frac12\operatorname{erfc}\!\left(\frac{x+\bar u a_T}{\sqrt2\,\tilde\kappa_T}\right)\right].
\end{equation}
The two integrals equal $\kappa_T^{\pm}=\langle\max(\pm\Delta,0)\rangle$, the mean positive and negative parts of a Gaussian displacement $\Delta$ with mean $\bar u a_T$ and variance $\tilde\kappa_T^2$,
\begin{equation}
    \kappa_t^{\pm}=\frac{\tilde\kappa_t}{\sqrt{2\pi}}\,\mathrm{e}^{-\bar u^2a_t^2/2\tilde\kappa_t^2}
    +\frac{\bar u\,a_t}{2}\left[\operatorname{erf}\!\left(\frac{\bar u\,a_t}{\sqrt2\,\tilde\kappa_t}\right)\pm1\right],
\end{equation}
which gives the CGF quoted in the End Matter of the \emph{Letter}. Hence $\ell\rho_a\kappa_T^{+}$ and $\ell\rho_b\kappa_T^{-}$ are the mean numbers of particles crossing the origin from the left and from the right, and for $\bar u=0$ both reduce to $\tilde\kappa_T/\sqrt{2\pi}$. As for RTPs (see Sec.~\ref{subsec:rtp_nonstat}), the CGF obeys $\mu_{\rm AOUP}(\lambda)=\mu_{\rm AOUP}(-\lambda-\tilde{\mathcal A}_T)$ with $\tilde{\mathcal A}_T=\log\big(\rho_a\kappa_T^{+}/\rho_b\kappa_T^{-}\big)$.

\subsection{Quenched initial setting}
The quenched setting corresponds to a typical initial profile $\psi(x,u,0)= \bar{\psi}(x,u)$, so that $\mathcal{F}[\psi_0]=0$. It leads to the initial condition:
\begin{align}
    \psi(x,u,0)\equiv\bar{\psi}(x,u) &= \bar{m}(u) \bar{\rho}(x),
\end{align}
while the Euler-Lagrange equations and the final time boundary condition remain exactly as in the annealed case.
The action~\eqref{eq: aoup_action_reduced} then reduces to
\begin{align}
    S_{\lambda, \rm opt}
=\int dx\,du\,\bar\psi(x,u)
\big[\lambda\Theta(x)-\hat\psi(x,u,0)\big],
\end{align}
which in terms of $\phi$ and $\hat{\phi}$ variables leads to the quenched CGF
\begin{align}
    \mu^{\rm qnch}_{\rm AOUP}(\lambda)=-\ell S_{\mathrm{opt}}
=\ell\int_{-\infty}^{\infty} dx\, \int_{-\infty}^{\infty}du\,\bar{\rho}(x)\bar{m}(u)
\ln\!\left[e^{-\lambda\Theta(x)}\hat\phi(x,u,0)\right].
\end{align}
It depends only on the conjugate density $\hat{\phi}$ which has the same solution as the annealed case in \eqref{eq: aoup_hatphi_sol} because the final time boundary condition is identical. Substituting the solution \eqref{eq: aoup_hatphi_sol} and using \(\bar m(-u)=\bar m(u)\), the step profile gives
\begin{align}
    \mu^{\rm qnch}_{\rm AOUP}(\lambda)
=\ell\int_0^\infty dx\int_{-\infty}^{\infty}du\,\bar m(u)
\Big\{&
\rho_a\ln\!\left[1+(e^\lambda-1)g_T(x,u)\right]+\rho_b\ln\!\left[1+(e^{-\lambda}-1)g_T(x,u)\right]
\Big\},
\end{align}
where 
\begin{align}
g_T(x,u)
=\frac12\operatorname{erfc}\!\left[
\frac{x-a_Tu}{\sqrt{2(\tilde\kappa_T^2-a_T^2)}}
\right] \,.
\end{align}
Introducing $\kappa_t^2=\tilde\kappa_t^2-a_t^2=2B_t$ and changing variables to \(z=(x-a_Tu)/(\sqrt{2}\kappa_T)\), the Maxwellian integral becomes
\[
\int_{-\sqrt{2}\kappa_Tz/a_T}^{\infty}du\,\bar m(u)
=\frac12\operatorname{erfc}\!\left(-\frac{z}{\xi_T}\right),
\qquad
\xi_t=\frac{a_t}{\kappa_t}.
\]
Relabelling \(z\) as \(u\), we obtain
\begin{align}
    \mu^{\mathrm{qnch}}_{\mathrm{AOUP}}(\lambda)
=\ell\,\frac{\kappa_T}{\sqrt{2}}
\int_{-\infty}^{\infty}du\,
\operatorname{erfc}\!\left(-\frac{u}{\xi_T}\right)
\left[\rho_aF_\lambda(u)+\rho_bF_{-\lambda}(u)\right]
\end{align}
where $F_\lambda(u)
=\ln\!\left[1+\frac12\operatorname{erfc}(u)(e^\lambda-1)\right]$. This is the CGF we presented in Eq.~(17a) of the \emph{Letter}.

The corresponding optimal phase space density is
\begin{equation}
    \psi(x,u,t)= 
\hat\phi(x,u,t)
\int_{-\infty}^{\infty}dy\,\int_{-\infty}^{\infty}dv\,
G_t(x,u\mid y,v)\,
\frac{\bar\rho(y)\bar m(v)}
{\hat\phi(y,v,0)}
\end{equation}
where $\hat{\phi}(x,u,t)$ is given in \eqref{eq: aoup_hatphi_sol} and $G_t$ is the forward AOUP phase-space propagator~\cite{jangid_2026}, expressed in our rescaled coordinates.
This expression of $\psi(x,u,t)$ is used for plotting the profiles in Fig.~2 of the \emph{Letter}.

\section{Hydrodynamics for non-interacting RTPs}
We consider a one-dimensional run-and-tumble particle (RTP) whose position $X(s)$ evolves according to
\begin{equation}
    \dot{X}(s) = V(s) + \sqrt{2D} \xi(s)\,,
    \label{eq:rtp_sde}
\end{equation}
where $V(s)\in\{+v_0,-v_0\}$ represents the velocity of the particle, $D$ is the thermal diffusion, and $\xi(s)$ is a Gaussian white noise with zero mean and correlation $\langle \xi(s) \xi(s')\rangle = \delta(s-s')$. The self-propelled velocity $V$ switches direction at a constant tumble rate $(2\tau)^{-1}$, so that in the stationary state $\langle V(s) V(s') \rangle = v_0^2 {\rm exp}\left(-\vert s - s^\prime\vert/\tau\right)$. The tumbles can also be  described by a Poisson counting process $N(s)$ with rate $(2\tau)^{-1}$ that records the cumulative number of tumbles up to time $s$. Over an infinitesimal interval $\dd s$, the increment $\dd N(s)=N(s+\dd s)-N(s)$ takes values $\{0,1\}$ with probabilities
\begin{equation}
    P\big(\dd N(s)=1\big)=(2\tau)^{-1}\,\dd s
    \qquad \text{and } \qquad
    P\big(\dd N(s)=0\big)=1-(2\tau)^{-1}\,\dd s \,,
    \label{eq:dN_increment}
\end{equation}
independently of the thermal noise. An event $\dd N(s)=1$ is a tumble, which can be formally expressed as
\begin{equation}
\dd V(s)=-2V(s)\,\dd N(s)\,.
    \label{eq:dsigma}
\end{equation}

For RTPs, the Dean--Kawasaki construction~\cite{1996_Dean_Langevin,2025_illien_Dean,Benichou_inter_2025} must be combined with the standard It\^{o} formula for jump--diffusion processes. Poissonian noise of this type also appears in the MFT of active lattice gases~\cite{2023_agranov_Macroscopic,2025_Mukherjee_Hydrodynamics}. We give the derivation for completeness. Over an infinitesimal time step $\dd s$, we examine the increment of the smooth function $f$
\begin{equation}
    \dd f = f\big(X(s+\dd s),\,V(s+\dd s)\big)-f\big(X(s),V(s)\big)\,.
    \label{eq:df_def}
\end{equation}

Since $V(s)$ is a two-state variable and $\dd N(s)\in\{0,1\}$, we do \emph{not} Taylor expand in $\dd V$. Instead, we note that
\begin{equation}
    f\big(X(s+\dd s),V(s+\dd s))
    =(1-\dd N)\,f(X(s+\dd s),V)+\dd N\,f(X(s+\dd s),-V)\,.
\end{equation}
This identity separates the contribution from no-tumble events (first term) and tumble events (second term). Equivalently 
\begin{equation}
    f\big(X(s+ \dd s),V(s+\dd s))
    =f(X(s+\dd s),V(s)) - \dd N(s)\, [f(X(s+\dd s),V(s))- f(X(s+\dd s),-V(s))]\,,
    \label{eq:jump_decomposition}
\end{equation}

For the spatial coordinate $X$, which evolves continuously, we apply the standard It\^{o} expansion at fixed $V$,
\begin{equation}
    f(X(s+\dd s),V)
    = f(X,V) + V\,\partial_X f(X,V)\,\dd s + D\,\partial_X^2 f(X,V)\,\dd s
      + \sqrt{2D}\,\partial_X f(X,V)\,\dd w + \mathcal{O}(\dd s^{3/2}),
    \label{eq:ito_expansion}
\end{equation}
where, $\dd w \sim \mathcal{O}(\dd s^{\tfrac{1}{2}})$ is the Wiener process. An analogous expression holds for $f(X+\dd X,-V)$. Since $\langle\dd N\rangle =\mathcal{O}(\dd s)$, the terms $\dd N\,\dd w$ and $\dd N\,\dd s$ vanish faster than $\dd s$,  $\mathcal{O}(\dd s^{\frac{3}{2}})$ and $\mathcal{O}(\dd s^{2})$, respectively and are thus neglected. 

Combining these results yields the standard Itô formula for jump--diffusion processes:
\begin{equation}
    \dd f\big(X(s),V(s)\big)
    = \big(V\,\partial_X f + D\,\partial_X^2 f\big)\dd s
    + \sqrt{2D}\,\partial_X f\,\dd w 
     + \big(f(X,-V)-f(X,V)\big)\dd N
\label{eq:ito_jump_final}
\end{equation}
This formula combines continuous diffusive dynamics with discrete jump processes, which we apply immediately to the system containing the self-propelling RTP particles. 

\subsection{Dean-Kawasaki equation}
We now extend this to a one-dimensional system of $N$ non-interacting RTPs following Dean's method~\cite{1996_Dean_Langevin}. Each particle evolves following~\eqref{eq:rtp_sde}  with independent thermal noise $\xi_i(s)$ and independent tumbling process $N_i(s)$.
We define the phase-space empirical density
\begin{equation}
\Psi(X,V, s)=\sum_{i=1}^N \delta\big(X-X_i(s)\big)\,\delta(V-V_i(s))
\label{eq:empirical_density}
\end{equation}

For RTPs, we use the discrete velocity integration convention
\begin{align}
    \int\mathrm{d}V\,f(V)\equiv
v_0\sum_{V=\pm v_0}f(V),
\qquad
\delta(V-V')\equiv\frac{1}{v_0}\delta_{V,V'}.
\end{align}
as it only has two values of the velocity. Therefore,
\begin{align}
    \Psi(X,V,s)=\frac{1}{v_0}
\sum_{i=1}^{N}\delta(X-X_i(s))\delta_{V,V_i(s)},
\end{align}
After rescaling \(V=v_0u\), velocity integration becomes \(\int\mathrm{d}u\equiv\sum_{u=\pm1}\), with delta kernel \(\delta(u-u')\equiv\delta_{u,u'}\)

By defining a single particle contribution, $\Psi_i(X,V, s)=\frac{1}{v_0}{\delta(X-X_i(s))\,\delta_{V, V_i(s)}}$, one has for an arbitrary smooth test function $f(X,V)$ 
\begin{equation}
v_0\int \dd X\sum_{V=\pm v_0} \Psi_{i}(X,V, s)\,f(X,V)=f\big(X_i(s),V_i(s)\big)\,.
\label{eq:test_identity}
\end{equation}
Differentiating in time and using It\^o calculus~\eqref{eq:ito_jump_final}, we obtain
\begin{equation}
\int \dd X \sum_{V=\pm v_0} \partial_s\Psi_i(X,V, s)f(X,V)
=\int \dd X \sum_{V=\pm v_0}\Psi_i(X,V, s)\Big[
V\partial_X f
+D\partial_X^2 f
+\sqrt{2D}\,\xi_i(s)\partial_X f
+h_i(s)\big(f(X,-V)-f(X,V)\big)
\Big],
\label{eq:weak_form_single}
\end{equation}
where $h_i(s)=\tfrac{\dd N_i(s)}{\dd s}$ is the Poissonian tumbling noise with generating functional
\begin{equation}
\left\langle \ee^{\int \dd s\,\lambda(s)h_i(s)}\right\rangle
=\ee^{ \frac{1}{2 \tau}\int \dd s\,(e^{\lambda(s)}-1)}.
\label{eq:MGF_h}
\end{equation}
This generating function is obtained by discretizing time, $s_n = n \Delta s$ and $\lambda_n = \lambda(s_n)$. Independence of the Poisson events at different times allows us to write
\begin{equation}
    \left\langle \ee^{\int \dd s\lambda(s)h_i(s)}\right\rangle
=\prod_{n = 0}^{M-1} \left\langle \ee^{\lambda_n \dd N_i(s_n)}\right\rangle = \prod_{n=0}^{M-1}\left(1- \frac{\Delta s}{2 \tau} + \frac{\Delta s}{2 \tau} \mathrm{e}^{\lambda_n}\right),
\end{equation}
where we used \eqref{eq:dN_increment}. Taking $\Delta s \to 0$ gives ~\eqref{eq:MGF_h}.

After integrating \eqref{eq:weak_form_single} by parts in $X$ and using the arbitrariness of $f$, we obtain,
\begin{equation}
\partial_s\Psi_i(X,V,s)
=D\partial_X^2\Psi_i(X,V, s) -V\partial_X\Psi_i(X,V, s)
-\partial_X\!\left(\sqrt{2D}\,\Psi_i(X,V, s)\,\xi_i(s)\right)+h_i(s)\left(\Psi_i(X,-V, s)-\Psi_i(X,V,s)\right).
\label{eq:single_particle_spde_interacting}
\end{equation}
Summing \eqref{eq:single_particle_spde_interacting} over $i$ yields a Dean-Kawasaki type equation for the empirical phase-space density $\Psi(X,V, s)$:
\begin{equation}
\partial_s\Psi(X,V, s)
=
D\,\partial_X^2\Psi(X,V, s) -V\,\partial_X\Psi(X,V,s)
-\partial_X\!\left(\sqrt{2D\,\Psi(X,V,s)}\,\eta_X(X,V, s)\right) +\eta_{V}(X,-V, s)-\eta_{V}(X,V, s)\,,
\label{eq:dean_rtp_interacting}
\end{equation}
where, $\sum_{i=1}^N \Psi_i(X,V, s)\xi_i(s)
=\sqrt{\Psi(X,V, s)}\eta_X(X,V, s)$ with $\eta_{X}(x, V, s)$ being a Gaussian white noise with zero mean and correlations $\langle \eta_X(X,V, s)\eta_X(X',V', s')\rangle=v_0^{-1}\delta_{V,V'}\delta(X-X')\delta(s-s')$. On the other hand, the Poissonian noise field $\eta_V$
is characterized by its cumulant generating functional
\begin{equation}
\log\left\langle
\ee^{\int \dd X  v_0 \sum_{V=\pm v_0}\int \dd s\,\eta_{V}(X,V, s)\,\lambda(X,V, s)}
\right\rangle
=\frac{v_0}{2 \tau}
\int \dd X \sum_{V=\pm v_0} \int \dd s\,\Psi(X,V, s)\,\big(e^{\lambda(X,V, s)}-1\big) \,.
\label{eq:GF_H_micro}
\end{equation}

This functional \eqref{eq:GF_H_micro} is obtained by evaluating the noise increments \(\dd s\,\eta_V\) over a single infinitesimal time step $\dd s$. The average is taken with the density at the beginning of the step held fixed, for which increments at different phase-space points are independent. Using, $\dd s\,\eta_{V}(X,V, s)\equiv \sum_{i=1}^N \dd N_i(s) \,\Psi_i(X,V, s)$ and delta structure of $\Psi_i$, yields 
\begin{equation}
    \left\langle
\ee^{v_0\int \dd X \sum_{V=\pm v_0} \int \dd s\,\eta_V(X,V, s)\,\lambda(X,V, s)}
\right\rangle = \left\langle \ee^{\sum_{i=1}^{N} \int \dd N_i(s)\, \lambda(X_i(s), V_i(s), s) }\right\rangle = \exp\Big({\frac{1}{2 \tau} \sum_{i=1 }^{N} \int \dd s (e^{\lambda(X_i(s), V_i(s), s)}-1)}\Big)
\end{equation}
After rewriting the sum over particles as an integral against the empirical density 
\begin{equation}
    \sum_{i=1}^{N} (\ee^{\lambda(X_i(s), V_i(s), s)}-1) = v_0\int\dd X \sum_{V=\pm v_0} \Psi(X, V, s) (\ee^{\lambda(X, V, s)}-1) 
\end{equation}
we get \eqref{eq:GF_H_micro}.
\\
\emph{Remark: Dean-Kawasaki for jump processes.}
For completeness, we note that the above construction does not rely on the two-state nature of $V$. Consider $N$ independent particles, each performing a continuous-time Markov jump process on a state space $\mathcal V$ (discrete or continuous), with no continuous motion and no other noise. A particle in state $V$ jumps to $V'$ with rate $W(V'|V)$. Let $\mathcal N_i(\dd s,\dd V')$ count the jumps of particle $i$ during $[s,s+\dd s]$ that land in $[V',V'+\dd V']$. This is a Poisson random measure with $\langle\mathcal N_i(\dd s,\dd V')\rangle=W(V'|V_i(s))\,\dd s\,\dd V'$, and it replaces the counting process $N_i(s)$. Following the same steps as for Eqs.~\eqref{eq:ito_jump_final}--\eqref{eq:dean_rtp_interacting}, the empirical density $\Psi(V,s)=\sum_i\delta(V-V_i(s))$ obeys
\begin{equation}
    \partial_s\Psi(V,s)
    = \int_{\mathcal V}\dd V'\Big[\Lambda(V'\!\to V,s)-\Lambda(V\!\to V',s)\Big],
    \label{eq:gj_dean}
\end{equation}
where $\Lambda(V\to V',s)\,\dd s\,\dd V'=\sum_i\delta\big(V-V_i(s)\big)\,\mathcal N_i(\dd s,\dd V')$ is the jump-flux field, i.e., the number of $V\to V'$ jumps in $[s,s+\dd s]$. As in Eq.~\eqref{eq:GF_H_micro}, its generating functional is
\begin{equation}
    \log\Big\langle \ee^{\int\dd s\int\dd V\int\dd V'\,\lambda(V,V',s)\,\Lambda(V\to V',s)}\Big\rangle
    = \int\dd s\int\dd V\int\dd V'\;\Psi(V,s)\,W(V'|V)\,\big(\ee^{\lambda(V,V',s)}-1\big).
    \label{eq:gj_GF}
\end{equation}
On average, $\langle\Lambda(V\to V',s)\rangle=W(V'|V)\Psi(V,s)$, so Eq.~\eqref{eq:gj_dean} reduces to the master equation, and $\Lambda$ adds the Poissonian fluctuations about it. Continuous motion, such as drift and thermal diffusion of $X$, simply adds its usual terms to Eq.~\eqref{eq:gj_dean}. For RTPs, $W(V'|V)=(2\tau)^{-1}\delta(V'+V)$ and $\Lambda(X,V\to-V,s)=\eta_V(X,V,s)$, which gives back Eqs.~\eqref{eq:dean_rtp_interacting}--\eqref{eq:GF_H_micro}.

\subsection{Rescaling}
To obtain the rescaled Eq.~(3) in the \emph{Letter} for RTPs, we introduce rescaling $(x, u, t) = (X/\ell, V/v_0, s/\tau)$, and replace $\psi(x, u, t) = v_0\Psi(\ell x,v_0 u,\tau t)$ in \eqref{eq:dean_rtp_interacting}. This  leads to 
\begin{equation}
\partial_t\psi(x,u, t)
= -u\,\mathrm{Pe}\,\partial_x\psi(x,u, t)
+\partial_x^2\psi(x,u, t)
-\partial_x\eta_x(x,u, t)
+\tilde{\eta}_u(x,-u, t)-\tilde{\eta}_u(x,u, t)\,
\label{eq:fh_rtp_mesoscopic}
\end{equation}
where $\eta_x$ is a zero mean space-time white noise with
$\langle \eta_x(x,u, t)\eta_x(x',u', t')\rangle=2\psi(x,u,t)\ell^{-1}\delta_{u,u'}\delta(x-x')\delta(t-t')$
while the tumbling noise $\tilde{\eta}_u(x,u, t)$ is a Poissonian field with statistical properties given in terms of generating functional following
\begin{equation}
\Big\langle
\ee^{\int \dd x \sum_{u}\int \dd t\,\tilde{\eta}_u(x,u, t)\,\lambda(x,u, t)
}\Big\rangle
=\ee^{
\frac{\ell}{2}\int \dd x \sum_{u}\int \dd t\,\psi(x,u,t)\,(\ee ^{\frac{\lambda(x,u,t)}{\ell}}-1)
}
\label{eq:GF_xi_mesoscopic}
\end{equation}
which is obtained from~\eqref{eq:GF_H_micro}.

The noise can be written in a zero mean representation ${\eta}_u$ by subtracting and adding $\psi/2$ leading to
\begin{align}\label{eq:app 75}
    \partial_t\psi
= -u\,\mathrm{Pe}\,\partial_x\psi
+\partial_x^2\psi
 -\frac{1}{2} \partial_u\psi(x,u,t)-\partial_u {\eta}_u (x,u,t) - \partial_x \eta_x (x,u,t)
\end{align}
where we have defined the discrete derivative $\partial_u \psi=\psi(x,u,t)-\psi(x,-u,t)$ and the noise ${\eta}_u$ has the generating function 
\begin{align}\label{eq:etau rtp}
    \left\langle
\exp\!\left[
\int\mathrm dx\sum_{u=\pm1}\int\mathrm dt\,
{\eta}_u(x,u,t)\lambda(x,u,t)
\right]
\right\rangle
=
\exp\!\left[
\frac{\ell}{2}
\int\mathrm dx\sum_{u=\pm1}\int\mathrm dt\,
\psi(x,u,t)
\left(
e^{\lambda(x,u,t)/\ell}
-1-\frac{\lambda(x,u,t)}{\ell}
\right)
\right]
\end{align}
This representation \eqref{eq:app 75} gives the hydrodynamic Eq.~(3) in the \emph{Letter}.

\section{Active macroscopic fluctuation theory for RTPs}

The transition probability from an initial state $\psi_0$ to the final state $\psi_T$ can be written exactly as we did for the AOUPs,
\begin{equation}
    \mathcal{P} = \int_{\psi_0}^{\psi_T}\mathcal{D}[\psi, \hat{\psi}] \, \mathrm{e}^{-\sum_{u=\pm 1}\int_0^T  \mathrm{d}t \int_{-\infty}^{\infty} \mathrm{d}x \, \left(\hat{\psi}\partial_t \psi+\hat{\psi}\boldsymbol{\nabla}\cdot{\boldsymbol{j}}[\psi]\right)} \left\langle\mathrm{e}^{\sum_{u=\pm 1}\int_0^T  \mathrm{d}t \int_{-\infty}^{\infty}\mathrm{d}x \, \eta_x \partial_x \hat{\psi} -\sum_{u=\pm 1}\int_0^T \mathrm{d}t \int_{-\infty}^{\infty} \mathrm{d}x \, \eta_u \partial_u \hat{\psi} } \right\rangle_{\boldsymbol{\eta}}\,.
\end{equation}
Note that for RTPs, $u=\pm 1$, so that $\partial_u$ is a discrete derivative, $\partial_{u} \psi(x, u, t) = \psi(x, u, t) -  \psi(x, - u, t)$. Due to this, $\sum_{u=\pm 1} f_u\,\partial_u g_u=\sum_{u=\pm 1}(\partial_u f_u)\,g_u$. From now on $\partial_u$ is understood as the discrete derivative. The averages over Gaussian noise $\eta_x$ is done similarly as in the case of AOUP, while the average over the noise $\eta_u$ is taken according to the generating functional~\eqref{eq:etau rtp} as follows
\begin{align}
    \left\langle \mathrm{e}^{\sum_{u=\pm 1}\int_0^T \mathrm{d}t \int_{-\infty}^{\infty} \mathrm{d}x \, \eta_u \left(-\partial_u \hat{\psi} \right)}\right\rangle_{\bold{\eta}_u} = \exp\left\{\frac{\ell}{2} \sum_{u=\pm1}\int_0^T \mathrm{d}t \int_{-\infty}^{\infty} \mathrm{d}x \,\psi\left(\mathrm{e}^{-\frac{\partial_u\hat{\psi}}{\ell}}-1 + \frac{\partial_u \hat{\psi}}{\ell}\right)\right\}.
\end{align}
At last, the rescaling $\hat{\psi}\rightarrow \ell \hat{\psi}$ leads to
\begin{equation}\label{eq: action_rtp}
\begin{aligned}
S[\psi,\hat{\psi}]
=&\int_0^T \!\!\!\!\mathrm{d}t \!\!\int_{-\infty}^{\infty}\!\! \mathrm{d}x
\!\!\sum_{u=\pm1}\Big\{
\hat{\psi}
\big(
\partial_t\psi
+u\mathrm{Pe}\,\partial_x\psi
-\partial_x^2\psi
\big)-\psi(\partial_x\hat{\psi})^2
-\frac{\psi}{2}
\big(
\mathrm{e}^{-\partial_u\hat{\psi}}-1
\big)
\Big\}
\end{aligned}
\end{equation}
which is Eq.~(19) of the \textit{Letter}.

Similar to the AOUP, the current CGF can be written as
\begin{align}
    S_\lambda[\psi, \hat{\psi}] =  \mathcal{F}[\psi_0]-\lambda \frac{Q_T}{\ell} + S[\psi, \hat{\psi}]
\end{align}
where current is defined as follows
\begin{align}
    Q_T =\ell\sum_{u=\pm1} \int_{0}^{\infty}\mathrm{d}x(\psi(x,u,T)-\psi(x,u,0))
\end{align}
and 
\begin{align}
    \mathcal{F}[\psi_0]= \sum_{u=\pm 1}\int_{-\infty}^{\infty} \mathrm{d}x [f(\psi)-f(\bar{\psi})-f'(\bar{\psi})(\psi-\bar{\psi})]
\end{align}
with free energy $f(r)=r \log r -r$ and $\bar{\psi}(x,u)$ is the initial mean phase-space density. For RTPs, the initial propulsion velocity $V_i$ is chosen, independently from the position, either $+v_0$ or $-v_0$ with equal probability. Therefore, the mean phase-space density follows directly from 
\begin{align}
\bar\Psi(X,V)
=\frac{1}{v_0}\left\langle\sum_i\delta(X-X_i)\delta_{V, V_i}\right\rangle=\rho_0(X)m_0(V).
\end{align}
with $m_0(V)=(2v_0)^{-1}\left(\delta_{V, v_0}+ \delta_{V, -v_0}\right)$. In rescaled coordinates, and for a piecewise smooth density profile $\rho_0(X) = \bar{\rho}(X/\ell)$, the resulting initial mean profile is $\bar\psi(x,u)=\bar{\rho}(x)/2$.

For large $\ell$, the path integral is dominated by its saddle point
\begin{align}\label{eq: rtp_cgf_var}
    \mu_{\rm RTP}(\lambda) \simeq -\ell\, S_\lambda[\psi, \hat{\psi}]\big|_{\rm saddle}.
\end{align}
Denoting $\mathcal L=\partial_x^2-u\mathrm{Pe}\,\partial_x-\frac12\partial_u$ and its adjoint $\mathcal L^\dagger=\partial_x^2+u\mathrm{Pe}\,\partial_x-\frac12\partial_u$, we obtain the Euler-Lagrange equations:
\begin{align}
\partial_t\psi
&=\mathcal L\psi
-2\partial_x(\psi\,\partial_x\hat\psi)
-\frac12\partial_u\!\left[
\psi\big(e^{-\partial_u\hat\psi}-1\big)
\right],\label{eq: rtp_EL_1}
\\
\partial_t\hat\psi
&=-\mathcal L^\dagger\hat\psi
-(\partial_x\hat\psi)^2
-\frac12\big(
e^{-\partial_u\hat\psi}-1+\partial_u\hat\psi
\big),\label{eq: rtp_el_2}
\end{align}
and the corresponding boundary conditions for the annealed problem
\begin{align}\label{eq: rtp_ann_bc}
    \hat\psi(x,u,T)=\lambda\Theta(x) \quad \text{and} \quad
\hat\psi(x,u,0)
=\lambda\Theta(x)+\ln\frac{\psi(x,u,0)}{\bar\rho(x)/2}.
\end{align}
Using the equations (\ref{eq: rtp_EL_1}, \ref{eq: rtp_el_2}), the optimal action can be written as
\begin{align}
S_{\lambda,\mathrm{opt}}[\psi, \hat{\psi}]
={}&\mathcal F[\psi_0]-\lambda\sum_{u=\pm 1}\int_{0}^{\infty} \mathrm{d}x\left(\psi(x,u,T)-\psi(x,u,0) \right)\nonumber\\
&+\int_0^Tdt\int_{-\infty}^{\infty} dx\sum_{u=\pm1}\psi
\left[
(\partial_x\hat\psi)^2
+\frac12\left\{
1-\big(1+\partial_u\hat\psi\big)e^{-\partial_u\hat\psi}
\right\}
\right].
\end{align}
The identity,
\begin{align}
\partial_t\sum_{u=\pm1}\psi\hat\psi
={}&\partial_x\sum_{u=\pm1}
\left[
\hat\psi\,\partial_x\psi
-\psi\,\partial_x\hat\psi
-u\mathrm{Pe}\,\psi\hat\psi
-2\psi\hat\psi\,\partial_x\hat\psi
\right]+\sum_{u=\pm1}\psi
\left[
(\partial_x\hat\psi)^2
+\frac12\left\{
1-(1+\partial_u\hat\psi)e^{-\partial_u\hat\psi}
\right\}
\right],
\end{align}
that can be easily checked using the Euler-Lagrange equations, further reduces the action to the following form
\begin{align}\label{eq: rtp_action_reduced}
    S_{\lambda,\text{opt}}[\psi, \hat{\psi}] = \mathcal{F}[\psi_0] -\lambda Q_T/\ell + \sum_{u=\pm 1}\int_{-\infty}^{\infty} \mathrm{d}x \left(
    \psi (x,u,T) \hat{\psi}(x,u,T) -\psi (x,u,0) \hat{\psi}(x,u,0) \right).
\end{align}

\subsection{Annealed initial setting}
For the boundary conditions \eqref{eq: rtp_ann_bc}, the action \eqref{eq: rtp_action_reduced} becomes 
\begin{align}
    S_{\lambda, \rm opt}[\psi, \hat{\psi}] =\sum_{u=\pm 1} \int_{-\infty}^{\infty} \mathrm{d}x \left(
    \bar{\psi} (x,u)-\psi(x,u,0)\right).
\end{align}
To solve the Euler Lagrange equations (\ref{eq: rtp_EL_1}, \ref{eq: rtp_el_2}), we do the same canonical transformation as done earlier for AOUP:  $\phi = \psi \mathrm{e}^{-\hat{\psi}}$ and $\hat{\phi} = \mathrm{e}^{\hat{\psi}}$. The Euler-Lagrange equations become
\begin{align}\label{eq: rtp_CH_EL}
    \partial_t \phi = \mathcal{L}\phi \quad \text{and} \quad \partial_t \hat{\phi} = -\mathcal{L}^{\dagger}\hat{\phi} \,,
\end{align}
with the boundary conditions
\begin{align}\label{eq: rtp_CH_BC}
    \phi(x,u,0)=\bar\psi(x,u)e^{-\lambda\Theta(x)} \quad \text{and} \quad
\hat\phi(x,u,T)=e^{\lambda\Theta(x)} \,,
\end{align}
from which we extract the CGF \eqref{eq: rtp_cgf_var}
\begin{align}\label{eq: rtp_ann_reduced}
    \mu_{\rm RTP}(\lambda) = -\ell S_{\lambda, \mathrm{opt}}
=\ell\int_{-\infty}^{\infty} dx\sum_{u=\pm1}\bar\psi(x,u)
\left[e^{-\lambda\Theta(x)}\hat\phi(x,u,0)-1\right] \,,
\end{align}
where $\bar{\psi}(x,u)=\bar{\rho}(x)/2$. The CGF only depends on $\hat{\phi}$ following the equation \eqref{eq: rtp_CH_EL} with the boundary conditions given in \eqref{eq: rtp_CH_BC}. The
solution is
\begin{align}\label{eq: rtp_hatphi_sol}
    \hat\phi(x,u,t)=1+(e^\lambda-1)g_{T-t}(x,u)
\end{align}
where
\begin{align}
    g_t(x,u)
=\frac12+\int_0^\infty
\frac{dk}{\pi k\omega_k}\,
e^{-(1/2+k^2)t}
\left[b_t(k)\sin(kx)+u\,c_t(k,x)\right] \,,
\end{align}
with $b_t(k)=\omega_k\cosh(\omega_k t)+\frac12\sinh(\omega_k t)$, $c_t(k,x)=\mathrm{Pe}\,k\,\sinh(\omega_k t)\cos(kx)$, and $\omega_k=\sqrt{\frac14-\mathrm{Pe}^2k^2}$. Now substituting the solution \eqref{eq: rtp_hatphi_sol} in the action \eqref{eq: rtp_ann_reduced} and using $g_t(-x,-u)=1-g_t(x,u)$ yields
\begin{align}\label{eq: RTP_annealed_CGF}
\mu_{\mathrm{RTP}}(\lambda)
&=\frac{\ell}{2}\sum_{u=\pm1}\int_{-\infty}^{0}dx\,g_T(x,u)
\left[\rho_a(e^\lambda-1)+\rho_b(e^{-\lambda}-1)\right]\\
&=\ell\,\tilde\nu_T
\left[\rho_a(e^\lambda-1)+\rho_b(e^{-\lambda}-1)\right],
\end{align}
where
\begin{align}\label{eq: rtp_tilde_nu}
\tilde\nu_t
=\frac12\sum_{u=\pm1}\int_{-\infty}^{0}dx\,g_t(x,u)=\int_0^\infty\frac{dk}{\pi k^2}
\left[
1-\frac{b_t(k)}{\omega_k}e^{-(1/2+k^2)t}
\right].
\end{align}

The corresponding optimal phase-space density is given by
\begin{equation}
    \psi(x,u,t)= 
\frac{1+(e^\lambda-1)g_{T-t}(x,u)}{2}
\left[
\rho_a\big(1-g_t(x,-u)\big)
+\rho_b e^{-\lambda}g_t(x,-u)
\right].
\end{equation}
The evolution of the optimal number density $\rho(x,t)=\sum_u \psi(x,u,t)$ and polarization $m(x,t)=\sum_u \, u\, \psi(x,u,t)$ is shown in Fig.~3 of the \emph{Letter}.

\subsubsection{Non-stationary initial state}\label{subsec:rtp_nonstat}
In our discussion so far, we chose the initial distribution of the propulsion $P(V)$ to be the stationary state of the propulsion dynamics. Here, we showcase the characteristic differences when a more general initial state is chosen. We show this explicitly for RTPs; the corresponding derivation for AOUPs is given in Sec.~\ref{subsec:aoup_nonstat}.

Consider initially that the direction for each particle is chosen $u=+1$ with probability $p$ and $u=-1$ with probability $1-p$. Therefore, $\bar{m}_p(u) = \frac{1+(2p-1)u}{2}$ which modifies the initial mean phase space density 
\begin{align}
    \bar{\psi}(x,u) = \bar{\rho}(x)\bar{m}_p(u) = \bar{\rho}(x)  \frac{1+(2p-1)u}{2}\,.
\end{align}
This modified initial distribution enters into the CGF given in Eq.~\eqref{eq: rtp_ann_reduced} resulting in 
\begin{align}
    \mu_{\mathrm{RTP}}(\lambda;p)
=\ell\Bigg\{&
\rho_a\left[\tilde\nu_T+\left(p-\frac12\right)a_T\right](e^\lambda-1)+\rho_b\left[\tilde\nu_T-\left(p-\frac12\right)a_T\right](e^{-\lambda}-1)
\Bigg\}
\end{align}
where $a_t = \mathrm{Pe}(1-\mathrm{e}^{-t})$ and $\tilde{\nu}_t$ is given in Eq.~\eqref{eq: rtp_tilde_nu}. Evidently, the feature of having an overall time dependence as a pre-factor goes away.  
More importantly, the CGF admits the symmetry
\begin{align}
    \mu_{\rm RTP}(\lambda, p) = \mu_{\rm RTP}(-\lambda-\mathcal{A}_T(p), p)
\end{align}
with a time-dependent shift
\begin{align}
    \mathcal A_T(p)
=
\log
\frac{
\rho_a\left[\tilde\nu_T+(p-\tfrac12)a_T\right]
}{
\rho_b\left[\tilde\nu_T-(p-\tfrac12)a_T\right]
} = \log
\frac{
\rho_a
}{
\rho_b
} + \log
\frac{
\tilde\nu_T+(p-\tfrac12)a_T
}{
\tilde\nu_T-(p-\tfrac12)a_T
} 
\end{align}
where the first term on the right-hand side is the same that appears in passive systems. 

This is a fluctuation symmetry of Gallavotti--Cohen type, but the shift $\mathcal A_T$ depends on activity and on time. Interestingly, when the density imbalance and the propulsion bias have opposite signs, there can be a value of $T$ at which the two terms in $\mathcal A_T$ cancel, so that the distribution of $Q_T$ is symmetric. 

\subsection{Quenched initial setting}
In the quenched setting, the typical initial profile is chosen, leading to a modification in the initial boundary condition
\begin{align}
    \psi(x,u,0) = \bar{\psi}(x,u) = \bar{\rho}(x)/2
\end{align}
while the final time boundary condition remains identical to the annealed one given in 
Eq.~\eqref{eq: rtp_ann_bc}. After using the boundary conditions and the canonical transformation, the action in Eq.~\eqref{eq: rtp_action_reduced} becomes
\begin{align}
    \mu_{\mathrm{RTP}}^{\mathrm{qnch}}(\lambda)
=-\ell S_{\mathrm{opt}}^{\mathrm{qnch}}
=\ell\int_{-\infty}^{\infty} dx\sum_{u=\pm1}\bar\psi(x,u)
\ln\left[e^{-\lambda\Theta(x)}\hat\phi(x,u,0)\right] \,.
\end{align}
Using the solution in Eq.~\eqref{eq: rtp_hatphi_sol}, we obtain
\begin{align}\label{eq: RTP_quenched_CGF}
    \mu_{\mathrm{RTP}}^{\mathrm{qnch}}(\lambda)
={}&\frac{\ell}{2}\sum_{u=\pm1}\int_{-\infty}^{0}dx\,
\Big[
\rho_a\ln\left\{1+(e^\lambda-1)g_T(x,u)\right\}
+\rho_b\ln\left\{1+(e^{-\lambda}-1)g_T(x,u)\right\}
\Big] \,.
\end{align}
The corresponding optimal phase-space density profile is given by
\begin{equation}
    \psi(x,u,t)=\frac{\hat\phi(x,u,t)}{2}
\sum_{v=\pm1}\int_{-\infty}^{\infty}dy\,
G_t(x,u\mid y,v)
\frac{\bar\rho(y)}{\hat\phi(y,v,0)}
\end{equation}
where
\begin{align}
G_t(x,u\mid y,v)
={}&
\int_0^\infty\frac{dk}{\pi}\,
e^{-(k^2+\frac12)t}
\Bigg[
\delta_{u,v}\cosh(\omega_kt)\cos\!\big(k(x-y)\big)\nonumber\\
&\qquad+
\frac{\sinh(\omega_kt)}{\omega_k}
\left\{
\frac{\delta_{u,-v}}{2}\cos\!\big(k(x-y)\big)
+\mathrm{Pe}\,ku\,\delta_{u,v}\sin\!\big(k(x-y)\big)
\right\}
\Bigg].
\end{align}
The number density and polarisation extracted from this optimal solution are shown in Fig.~3 of the \emph{Letter}. 

\section{Microscopic derivation for the CGF in RTPs}

To obtain the CGF for annealed and quenched ensembles, we follow the discussions given in \cite{Derrida_2009,2015_sadhu_large,2020_Banerjee_Current,jangid_2026}. The time-integrated current $Q_{\mathcal{T}}$ is defined as the total number of particles ($R_{\mathcal{T}}$) that were initially at position $X \leq 0$ and are found at $X > 0$, minus  the total number of particles ($L_{\mathcal{T}}$) that were initially at position $X > 0$ and
are found at $X \leq 0$ at time $\mathcal{T}$. The generating function averaged over the trajectories is given by
\begin{equation}
    \langle\mathrm{e}^{\lambda Q_{\mathcal{T}}}\rangle = \langle\mathrm{e}^{\lambda(R_{\mathcal{T}}-L_{\mathcal{T}})}\rangle
\end{equation}
For non-interacting particles, the evolution averages of $R_t$ and $L_t$ can be performed independently.
\begin{equation}\label{eq: evolution average}
    \langle\mathrm{e}^{\lambda Q_{\mathcal{T}}}\rangle  = \langle\mathrm{e}^{\lambda R_{\mathcal{T}}}\rangle_{} \langle e^{-\lambda L_{\mathcal{T}}}\rangle_{} = \prod_{i}F_{\mathcal{T}}(\lambda, X_0^{i},V_{0}^{i})
\end{equation}
where  $X_0^{i} \equiv X_i(0)$ and $V_0^{i} \equiv V_i(0)$ are the initial position and initial direction of the $i^{th}$ particle, respectively. The function $F_{\mathcal{T}}(\lambda, X_0^{i}, V_0^{i})$ represents the contribution of a single particle to the total flux up to time ${\mathcal{T}}$,
\begin{equation}\label{eq: F_t}
    F_{\mathcal{T}}(\lambda,X_0,V_0)=
    \begin{cases}
        \left<\mathrm{e}^{\lambda \Theta(X)} \right> & \text{for $X_0\leq0$}\\
        \left<\mathrm{e}^{-\lambda \Theta(-X)}\right> & \text{for $X_0>0$}
    \end{cases}
\end{equation}
where $\Theta(x)$ is the Heaviside step function. This can be further simplified to
\begin{equation}\label{eq: F_t_simp}
    F_{\mathcal{T}}(\lambda,X_0,V_0)=
    \begin{cases}
        1 + (e^\lambda -1) \int_{0}^{\infty} \mathrm{d}  X \, g_{\mathcal{T}}(X |X_0, V_0) & \text{ $X_0\leq0$}\\
        1 + (e^{-\lambda} -1) \int_{-\infty}^{0} \mathrm{d}  X \, g_{\mathcal{T}}(X |X_0, V_0) & \text{ $X_0>0$}
    \end{cases}
\end{equation}
We used $\mathrm{e}^{\lambda \Theta(X)} = 1+ (\mathrm{e}^{\lambda}-1) \Theta(X)$ and $g_{\mathcal{T}}(X | X_0, V_0) $ is the propagator for a particle that starts at position  $X_0$  with direction  $V_0$  to be found at position  $X$  at time  ${\mathcal{T}}$ irrespective of final direction $V$. Therefore, $g_{\mathcal{T}}(X\vert X_0, V_0) = \sum_{V} g_{\mathcal{T}}(X, V\vert X_0, V_0)$. For an RTP with thermal diffusion $D$, defined in \eqref{eq:rtp_sde}, the propagator is known~\cite{2018_malakar_Steady}
\begin{subequations}\label{eq:RTP_prop}
\begin{equation}
    g_{\mathcal{T}}(X, V|X_0,V_0)
    =\int_{-\infty}^{\infty}\frac{\dd k}{2\pi}\;e^{ik(X-X_0)}e^{-(Dk^2+\alpha){\mathcal{T}}}\,A_{\mathcal{T}}(k,V,V_0),
\end{equation}
where $\alpha = \tfrac{1}{2 \tau}$ and
\begin{equation}
    A_{\mathcal{T}}(k, V, V_0) = \delta_{V, V_0} \left( \cosh \omega_k {\mathcal{T}} - \frac{i V  k }{\omega_k} \sinh \omega_k {\mathcal{T}} \right) + ( 1 - \delta_{V, V_0}) \frac{\alpha}{\omega_k} \sinh \omega_k {\mathcal{T}} \quad \text{with} \quad \omega_k=\sqrt{\alpha^2-v_0^2k^2}.
\end{equation}
\end{subequations}

The effect of different initial conditions~\cite{Derrida_MFT_2009} will be discussed separately in the following subsections.  

\subsection{Annealed initial setting}\label{subsec: RTP_Ann}
For the annealed ensemble, we average over the initial self-propulsion velocity and positions immediately after the evolution average \eqref{eq: evolution average}. Specifically, for RTPs, the initial self-propulsion velocities $V_0^{i}$ are distributed with probability $p(V_0) = \frac12(\delta_{V_0,v_0}+\delta_{V_0,-v_0})$ and initial positions distributed with uniform density $\rho_{a(b)}$ to the left (right) of the origin, which leads to

\begin{equation}\label{eq: annealed position average}
    \overline{\left<\mathrm{e}^{\lambda Q_{\mathcal{T}}}\right>} = 
    \prod_{X_0 \leq 0 } \left( \rho_a \, \mathrm{d}X_0 \, F_{\mathcal{T}}(\lambda,X_0) + ( 1 - \rho_a \, \mathrm{d}X_0)\right) \prod_{X_0 > 0 } \left( \rho_b \, \mathrm{d}X_0 \, F_{\mathcal{T}}(\lambda,X_0) + ( 1 - \rho_b \, \mathrm{d}X_0)\right),
\end{equation}
where $\rho_{a(b)}  \mathrm{d}X_0$ is the probability of finding a particle within an infinitesimal interval $\mathrm{d}X_0$ to the left(right) of the origin and $1 - \rho_{a(b)}\mathrm{d}X_0$ is the probability of no particle being present in that interval, with 
\begin{equation}
    F_{\mathcal{T}}(\lambda, X_0) = 
    \begin{cases}
        1 + (\ee^{\lambda }-1)\int_{0}^{\infty} \dd X \tilde{g}_{\mathcal{T}}(X\vert X_0), \quad &\text{for} \quad X_0 <0 \\
        1 + (\ee^{-\lambda }-1)\int_{-\infty}^{0} \dd X \tilde{g}_{\mathcal{T}}(X\vert X_0)\quad &\text{for} \quad X_0 \geq 0.
    \end{cases}\label{eq:averaged_v0_F}
\end{equation}
Here $\tilde{g}_{\mathcal{T}}(X\vert X_0) = \sum_{V_0} p (V_0) g_{\mathcal{T}}(X|X_0, V_0)$ is the  averaged propagator over initial velocity. 
Taking the logarithm on both sides of~\eqref{eq: annealed position average} yields,
\begin{equation}\label{eq: mu_aa}
    \mu_{\rm{RTP}}(\lambda) = \ln{\overline{\left\langle e^{\lambda Q_{\mathcal{T}}} \right\rangle}} =  \rho_a \int_{-\infty}^{0} \mathrm{d}X_0 \left( F_{\mathcal{T}}(\lambda, X_0) - 1 \right)+ \rho_b \int_{0}^{\infty} \mathrm{d}X_0 \left( F_{\mathcal{T}}(\lambda, X_0) - 1 \right).
\end{equation}
This can be simplified using~\eqref{eq:averaged_v0_F} to
\begin{equation}
    \mu_{\rm{RTP}}(\lambda) = (\rho_a (\ee^{\lambda}-1) + \rho_b (\ee^{-\lambda}-1))  \int_{0}^{\infty} \dd X_0 \int_{-\infty}^{0} \dd X \tilde{g}_{\mathcal{T}}(X\vert X_0),
\end{equation}
where we used the translation invariance and reflection symmetry of the velocity-averaged propagator. This single particle marginal propagator can be further computed easily by using~\eqref{eq:RTP_prop} and we arrive at
\begin{subequations}
\begin{equation}
    \mu_{\rm RTP}(\lambda) = (\rho_a (\ee^{\lambda}-1) + \rho_b (\ee^{-\lambda}-1))\frac{1}{\pi}\int_0^\infty \dd k\;\frac{1-A_\mathcal{T}(k)}{k^2} \,,
\end{equation}
with 
\begin{equation}\label{eq:A_Tk_rtp}
    A_{\mathcal{T}}(k) =e^{-(Dk^2+\alpha){\mathcal{T}}}\Big[\cosh(\omega_k {\mathcal{T}})+\frac{\alpha}{\omega_k}\sinh(\omega_k {\mathcal{T}})\Big] \,.
\end{equation}
\end{subequations}
Under the hydrodynamic rescaling $X=\ell x$, $\mathcal{T}=\tau T$,
and $V=v_0u$, with $\tau=(2\alpha)^{-1}$, $\ell=\sqrt{D\tau}$,
and $\mathrm{Pe}=v_0\tau/\ell$, changing the integration variable
$k\to k/\ell$ gives
\begin{equation}
\frac{1}{\pi}\int_0^\infty \mathrm{d}k\,
\frac{1-A_{\mathcal{T}}(k)}{k^2}
=
\ell\int_0^\infty\frac{\mathrm{d}k}{\pi k^2}
\left[
1-\mathrm{e}^{-(k^2+\frac12)T}\frac{b_T(k)}{\omega_k}
\right]
=\ell\,\tilde{\nu}_T.
\end{equation}
The microscopic CGF therefore coincides exactly with the MFT result
in Eq.~\eqref{eq: RTP_annealed_CGF} and Eq.~(21a) of the \emph{Letter}. Additionally, these microscopic calculations also recover the results in the limit \(D\to0\) obtained in a recent work \cite{2026_touzo_Density}, where the current large deviation for RTPs is studied in the absence of thermal noise.

\subsection{Quenched initial setting}

In the quenched ensemble, we first take the logarithm of the evolution average~\eqref{eq: evolution average} followed by the average over initial positions and directions, yielding  
\begin{equation}\label{eq:RTP_qnch}
    \mu_{\rm RTP}^{\rm qnch}(\lambda) = \overline{\log\langle e^{\lambda Q_{\mathcal{T}}}\rangle} =  \sum_{V_0} p(V_0) \left\{\rho_a \int_{-\infty}^{0} \mathrm{d} X_0 \, \ln F_{\mathcal{T}}(\lambda,X_0, V_0)  + \rho_b \int_{0}^{\infty}\mathrm{d} X_0 \ln F_{\mathcal{T}}(\lambda,X_0, V_0)\right\},
\end{equation}
with $F_{\mathcal{T}}(\lambda,X_0, V_0)$ given in \eqref{eq: F_t_simp}. This microscopic calculation agrees in the limit $D\to0$ with the results of \cite{2026_touzo_Density} in the absence of thermal noise. The hydrodynamic rescaling $X_0=\ell x_0$ yields the quenched CGF of Eq.~\eqref{eq: RTP_quenched_CGF}. 

\paragraph{Variance:} Expanding~\eqref{eq:RTP_qnch} up to the second order in $\lambda$, gives the second cumulant as 
\begin{equation}\label{eq:rtp_qnch_var_1}
    \langle Q_{\mathcal{T}}^2\rangle_c=(\rho_a + \rho_b)\left[\sum_{V_0}p(V_0)\int_{-\infty}^0 \dd X_0\int_0^\infty \dd X\;
    g_{\mathcal{T}}(X|X_0,V_0)\Big(1-\int_0^\infty \dd Z\,g_{\mathcal{T}}(Z|X_0,V_0)\Big)\right],
\end{equation}
where $g_{\mathcal{T}}(X|X_0,V_0)$ can be obtained using ~\eqref{eq:RTP_prop}, 
\begin{equation}
    g_{\mathcal{T}}(X|X_0,V_0) = \int\frac{\dd k}{2\pi}\;e^{ik(X-X_0)}(A_{\mathcal{T}}(k) -i \frac{V_0}{v_0} B_{\mathcal{T}}(k)), \quad \text{with} \quad  B_{\mathcal{T}}(k) = \frac{v_0 k}{\omega_k}\sinh(\omega_k {\mathcal{T}})e^{-(Dk^2+\alpha){\mathcal{T}}}
\end{equation}
and $A_T(k)$ is given in \eqref{eq:A_Tk_rtp}.
The half-space probability in \eqref{eq:rtp_qnch_var_1} is given by
\begin{equation}
    \int_{0}^{\infty} \dd Z g_{\mathcal{T}}(Z\vert X_0, V_0) = w_1(X_0) + \frac{V_0}{v_0} w_2(X_0),
\end{equation}
where, to simplify the calculations further, we define 
\begin{equation}
    w_1(X_0) = \Theta(X_0) - \frac{1}{\pi} \int_{0}^{\infty} \frac{\dd k}{k} (1 - A_{\mathcal{T}}(k)) \sin (k X_0), \quad \text{and} \quad w_2(X_0) = \frac{1}{\pi} \int_{0}^{\infty} \frac{\dd k}{k} B_{\mathcal{T}}(k) \cos(k X_0).
\end{equation}
Substituting this in \eqref{eq:rtp_qnch_var_1}, we arrive at 
\begin{equation}
    \langle Q_{\mathcal{T}}^2 \rangle_c = (\rho_a + \rho_b)\Big[\int_{-\infty}^{0} \dd X_0\sum_{V_{0}=\pm v_0} \frac{1}{2} (w_1(X_0) + \frac{V_0}{v_0} w_2(X_0)) ( 1 - w_1(X_0) - \frac{V_0}{v_0}w_2(X_0))\Big],
\end{equation}
where $p(V_0) = \tfrac{1}{2}$. After averaging over $V_0$, we arrive at 
\begin{equation}
    \langle Q_{\mathcal{T}}^2 \rangle_c =(\rho_a + \rho_b)\int_{-\infty}^{0} \dd X_0 \{ w_1(X_0) - w_1(X_0)^2-w_2(X_0)^2\}.
\end{equation}
After calculating these integrals exactly, we arrive at
\begin{align}
    \langle Q_{\mathcal{T}}^2 \rangle_c &= (\rho_a+\rho_b) \left[\frac{1}{\pi}\int_0^\infty dk\;\frac{1-A_{\mathcal{T}}(k)}{k^2}
-\frac{1}{2\pi}\int_0^\infty dk\;\frac{(1-A_{\mathcal{T}}(k))^2+B_{\mathcal{T}}(k)^2}{k^2}\right]\\
&=\frac{\rho_a+\rho_b}{2\pi}
\int_0^\infty\frac{\mathrm dk}{k^2}
\left[
1-A_{\mathcal T}(k)^2-B_{\mathcal T}(k)^2
\right]
\end{align}
using the standard identities  
\begin{equation}
\int_0^\infty da\;\sin(ka)\sin(qa)=\frac{\pi}{2}\delta(k-q),\qquad
\int_0^\infty da\;\cos(ka)\cos(qa)=\frac{\pi}{2}\delta(k-q).
\label{eq:parseval_sc}
\end{equation}

In the rescaled units, this reads
\begin{equation}
    \langle Q_T^2\rangle_c=\ell\,\frac{\rho_a+\rho_b}{2\pi}\int_0^\infty\frac{\dd k}{k^2}
    \left[1-\frac{b_T(k)^2+\mathrm{Pe}^2k^2\sinh^2(\omega_kT)}{\omega_k^2}\,\ee^{-(1+2k^2)T}\right],
\end{equation}
which is plotted in the inset of Fig.~1(d) of the \emph{Letter}. For large $\mathrm{Pe}$, it grows as $\ell(\rho_a+\rho_b)\,\mathrm{Pe}\,T^2/4$ in the regime $\mathrm{Pe}^{-2/3}\ll T\ll1$, whereas for AOUPs the quenched variance grows as $\ell(\rho_a+\rho_b)\,\mathrm{Pe}\,T^{3/2}/\sqrt{6\pi}$ for $\mathrm{Pe}^{-1}\ll T\ll1$.

\section{Active lattice gas}
Here, we provide a phase-space hydrodynamics description of a non-interacting active lattice gas and show that in the macroscopic continuum limit, its current large deviations are exactly those of RTPs. This is a non-interacting version of the interacting model studied in \cite{2025_Mukherjee_Hydrodynamics}, where hydrodynamics in terms of number density and polarisation fields was presented. Here, we discuss an equivalent hydrodynamics in phase space.

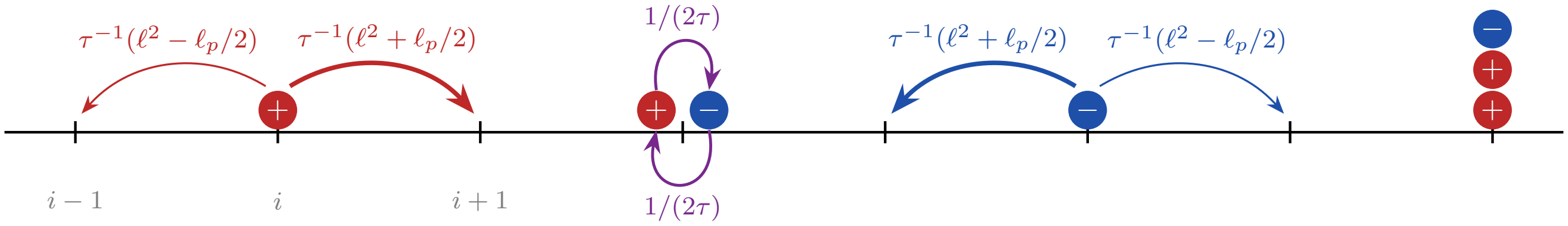
\begin{figure}[h]
\centering
\begin{tikzpicture}[>=Stealth, x=2.2cm, y=1cm, every node/.style={font=\footnotesize}]
  \definecolor{tumblec}{RGB}{120,40,140}
  \tikzset{part/.style={circle, minimum size=0.42cm, inner sep=0pt, text=white, font=\bfseries\small}}
  \draw[thick, black] (-0.35,0) -- (7.35,0);
  \foreach \k in {0,...,7} \draw[thick, black] (\k,-0.12) -- (\k,0.12);
  \foreach \k/\lab in {0/{i-1},1/{i},2/{i+1}}
    \node[gray] at (\k,-0.75) {$\lab$};

  \node[part, fill=plusc] at (1,0.24) {$+$};
  \draw[->, plusc, line width=1.4pt] (1.06,0.5) to[bend left=40]
        node[midway, above] {$\tau^{-1}(\ell^2+\ell_p/2)$} (1.97,0.2);
  \draw[->, plusc, line width=0.6pt] (0.94,0.5) to[bend right=40]
        node[midway, above] {$\tau^{-1}(\ell^2-\ell_p/2)$} (0.03,0.2);

  \node[part, fill=plusc]  (b) at (2.87,0.24) {$+$};
  \node[part, fill=minusc] (c) at (3.13,0.24) {$-$};
  \draw[->, tumblec, line width=0.9pt] (b.north) .. controls (2.82,1.15) and (3.18,1.15) ..
        node[midway, above] {$1/(2\tau)$} (c.north);
  \draw[->, tumblec, line width=0.9pt] (c.south) .. controls (3.2,-0.75) and (2.8,-0.75) ..
        node[midway, below] {$1/(2\tau)$} (b.south);

  \node[part, fill=minusc] at (5,0.24) {$-$};
  \draw[->, minusc, line width=1.4pt] (4.94,0.5) to[bend right=40]
        node[midway, above] {$\tau^{-1}(\ell^2+\ell_p/2)$} (4.03,0.2);
  \draw[->, minusc, line width=0.6pt] (5.06,0.5) to[bend left=40]
        node[midway, above] {$\tau^{-1}(\ell^2-\ell_p/2)$} (5.97,0.2);

  \node[part, fill=plusc]  at (7,0.24) {$+$};
  \node[part, fill=plusc]  at (7,0.68) {$+$};
  \node[part, fill=minusc] at (7,1.12) {$-$};
\end{tikzpicture}
\caption{Sketch of the model. Non-interacting particles with orientation $u=+1$
(red) and $u=-1$ (blue) hop on a one-dimensional lattice, and any number of them
may occupy the same site. The hopping rates are indicated next to the arrows; the thicker
arrow marks the larger rate. Each particle tumbles, $u\to-u$, with rate
$1/(2\tau)$ (purple arrows).}
\label{fig:SM-lattice}
\end{figure}

The model is described on a one-dimensional lattice with sites
$i\in\mathbb Z$. Each particle carries an internal orientation $u\in\{-1,+1\}$,
so that the state of the system is specified by the phase-space occupation numbers
$n_i^u(s)$, i.e.\,, the number of particles with orientation $u$ on site $i$.
A particle of orientation $u$ hops to the right neighbour with rate
$\tau^{-1}(\ell^2+u\ell_p/2)$ and to the left neighbour with rate
$\tau^{-1}(\ell^2-u\ell_p/2)$ with $\ell^2>\ell_p/2$, and it flips its orientation, $u\to-u$, with rate $1/(2\tau)$.
The two orientations are illustrated in Fig.~\ref{fig:SM-lattice}: particles with
$u=+1$ ($u=-1$) are biased to the right (left), and a tumble reverses the bias. The parameters in the rates play the same role as in the \emph{Letter}, with $\tau$ being the persistence time, $\ell_p$ the persistence length, $\ell$ the diffusive length, and speed $v_0=\ell_p/\tau$.

\subsection{Path-integral representation}

For deriving the corresponding MFT we take a discrete path integral approach described in~\cite{2025_Mukherjee_Hydrodynamics}. We discretise time, $s_k=k\,\mathrm{d} s$ with $k=0,\dots,M-1$ and $M\mathrm{d} s=s_f$. Let
$B_i^u(s_k)$ denote the net number of particles having the orientation $u$ crossing the bond
$(i,i+1)$ from left to right during $[s_k,s_k+\mathrm{d} s]$, and $K_i^u(s_k)$ the number
of tumbles $u\to-u$ on site $i$ in the same interval. Particle conservation in
phase space reads
\begin{equation}
  n_i^u(s_{k+1})-n_i^u(s_k)
  = B_{i-1}^u(s_k)-B_i^u(s_k)-K_i^u(s_k)+K_i^{-u}(s_k).
  \label{eq:SM-conservation}
\end{equation}
To the first order in $\mathrm{d} s$, the increments are independent random variables whose
statistics, conditioned on the configuration at $s_k$, are summarised in
Table~\ref{tab:SM-events}.

\begin{table}[h]
\caption{Elementary events during $[s_k,s_k+\mathrm{d} s]$ and their probabilities. With the
complementary probability, $1-O(\mathrm{d} s)$, all increments vanish.}
\label{tab:SM-events}
\begin{ruledtabular}
\begin{tabular}{lcl}
event & increment & probability \\
\colrule
hop $i\to i+1$ of a $u$-particle & $B_i^u=+1$ & $\tau^{-1}(\ell^2+u\ell_p/2)\,n_i^u\,\mathrm{d} s$ \\
hop $i+1\to i$ of a $u$-particle & $B_i^u=-1$ & $\tau^{-1}(\ell^2-u\ell_p/2)\,n_{i+1}^u\,\mathrm{d} s$ \\
tumble $u\to-u$ on site $i$ & $K_i^u=1$ & $(2\tau)^{-1}\,n_i^u\,\mathrm{d} s$ \\
\end{tabular}
\end{ruledtabular}
\end{table}

The transition probability between two configurations is obtained by enforcing
Eq.~\eqref{eq:SM-conservation} for every site, orientation, and time step,
\begin{equation}
  P\big[n(s_f)\,|\,n(0)\big] = \sum_{n(s_1),\dots,n(s_{M-1})}\;
  \prod_{k=0}^{M-1}\prod_{i,u}
  \Big\langle \delta_{\,n_i^u(s_{k+1})-n_i^u(s_k),\;
  B_{i-1}^u-B_i^u-K_i^u+K_i^{-u}}\Big\rangle_{B,K},
\end{equation}
where all increments are evaluated at $s_k$. Since the occupation numbers are integers,
we use the integral representation of the Kronecker delta,
\begin{equation}
  \delta_{a,b}=\frac{1}{2\pi i}\int_{-i\pi}^{i\pi}\mathrm{d}\hat n\;e^{-\hat n(a-b)},
  \qquad a,b\in\mathbb Z,
\end{equation}
with one response field $\hat n_i^u(s_k)$ per constraint, and obtain
\begin{equation}
  P\big[n(s_f)\,|\,n(0)\big] = \int\mathcal D[n,\hat n]\,
  \prod_{k=0}^{M-1}
  e^{-\sum_{i,u}\hat n_i^u\left[n_i^u(s_{k+1})-n_i^u(s_k)\right]}\,
  \Big\langle e^{\sum_{i,u}\hat n_i^u\left(B_{i-1}^u-B_i^u-K_i^u+K_i^{-u}\right)}
  \Big\rangle_{B,K}.
  \label{eq:SM-P-discrete}
\end{equation}
Relabelling the sums, the exponent inside the average becomes
$\sum_{i,u}\big[(\hat n_{i+1}^u-\hat n_i^u)B_i^u
+(\hat n_i^{-u}-\hat n_i^u)K_i^u\big]$, so that each bond and each site
contributes independently. With Table~\ref{tab:SM-events},
\begin{equation}
  \Big\langle e^{\sum_{i,u}\hat n_i^u\left(B_{i-1}^u-B_i^u-K_i^u+K_i^{-u}\right)}
  \Big\rangle_{B,K} = e^{\mathrm{d} s\,H[n,\hat n]}+O(\mathrm{d} s^2),
\end{equation}
with the Hamiltonian
\begin{align}
  H={}& \frac{\ell^2}{\tau}\sum_{i,u}\Big[
    \big(e^{\hat n_{i+1}^u-\hat n_i^u}-1\big)n_i^u
   +\big(e^{\hat n_i^u-\hat n_{i+1}^u}-1\big)n_{i+1}^u\Big]
   \nonumber\\
  &+\frac{\ell_p}{2\tau}\sum_{i,u}u\Big[
    \big(e^{\hat n_{i+1}^u-\hat n_i^u}-1\big)n_i^u
   -\big(e^{\hat n_i^u-\hat n_{i+1}^u}-1\big)n_{i+1}^u\Big]
  +\frac{1}{2\tau}\sum_{i,u}\big(e^{\hat n_i^{-u}-\hat n_i^u}-1\big)n_i^u .
  \label{eq:SM-Hlat}
\end{align}
Taking $\mathrm{d} s\to0$ in Eq.~\eqref{eq:SM-P-discrete} gives
\begin{equation}
  P\big[n(s_f)\,|\,n(0)\big] = \int\mathcal D[n,\hat n]\;
  \exp\Big\{-\int_0^{s_f}\mathrm{d} s\,\Big[\sum_{i,u}\hat n_i^u\,\partial_s n_i^u
  -H\Big]\Big\}.
  \label{eq:SM-P-lattice}
\end{equation}

\subsection{Continuum limit and the MFT action}

For a continuum limit at the macroscopic scale, we introduce rescaled position and time
\begin{equation}
  x=\frac{i}{\ell},\qquad t=\frac{s}{\tau},
  \label{eq:SM-scaling}
\end{equation}
for a large $\ell$,
together with the phase-space density and its conjugate field, 
\begin{equation}
  n_i^u(s) = \psi(x,u,t),\qquad \hat n_i^u(s)=\hat\psi(x,u,t).
\end{equation}
Therefore, the
exponent in Eq.~\eqref{eq:SM-P-lattice} becomes
\begin{equation}
  \int_0^{s_f}\mathrm{d} s\,\Big[\sum_{i,u}\hat n_i^u\,\partial_s n_i^u-H\Big]
  =\int_0^{t_f}\mathrm{d} t\,\Big[\sum_{i,u}\hat n_i^u\,\partial_t n_i^u-\tau H\Big],
  \qquad t_f=\frac{s_f}{\tau}.
\end{equation}
We further define the
P\'eclet number $\mathrm{Pe} = \frac{\ell_p}{\ell}$.
Expanding $\hat n_{i+1}^u-\hat n_i^u=\ell^{-1}\partial_x\hat\psi+O(\ell^{-2})$ and
$n_{i+1}^u-n_i^u=\ell^{-1}\partial_x\psi+O(\ell^{-2})$, Eq.~\eqref{eq:SM-Hlat} becomes, to leading order in $\ell^{-1}$,
\begin{equation}
  \ell\int\mathrm{d} x\,\sum_u\Big[\psi\big(\partial_x\hat\psi\big)^2
  -\partial_x\psi\,\partial_x\hat\psi
  +u\mathrm{Pe}\,\psi\,\partial_x\hat\psi\Big],
\end{equation}
where the term $\psi(\partial_x\hat\psi)^2$ collects equal contributions from $n_i^u$
and $n_{i+1}^u$, and the drift comes from the difference $u\ell_p$ between the right and left hopping rates. In these units the diffusion constant is one.
The tumbling term is local and carries over without expansion, with rate $1/2$. Writing
$\psi_u\equiv\psi(x,u,t)$ and $\hat\psi_u\equiv\hat\psi(x,u,t)$
for brevity, we arrive at
\begin{equation}
  P\big[\psi(t_f)\,|\,\psi(0)\big] = \int\mathcal D[\psi,\hat\psi]\;e^{-\ell\,S[\psi,\hat\psi]},
  \label{eq:SM-P-cont}
\end{equation}
with the MFT action
\begin{equation}
  S[\psi,\hat\psi] = \int_0^{t_f}\mathrm{d} t\int_{-\infty}^{\infty}\mathrm{d} x\,
  \Big\{\sum_{u=\pm1}\hat\psi_u\,\partial_t\psi_u - \mathcal{H}\Big\}
  \label{eq:SM-action}
\end{equation}
and Hamiltonian density
\begin{equation}
  \mathcal{H} = \sum_{u=\pm1}\Big[\psi_u\big(\partial_x\hat\psi_u\big)^2
  -\partial_x\psi_u\,\partial_x\hat\psi_u
  +u\,\mathrm{Pe}\,\psi_u\,\partial_x\hat\psi_u
  +\frac{1}{2}\,\psi_u\big(e^{\hat\psi_{-u}-\hat\psi_u}-1\big)\Big].
  \label{eq:SM-Hamiltonian}
\end{equation}

The first two terms describe diffusion with unit diffusion constant and corresponding noise, the
third self-propulsion along $u$, and the last tumbling. The action in
Eq.~\eqref{eq:SM-P-cont} is identical to that for RTP in Eq.~\eqref{eq: action_rtp} and leads to the same current statistics.

The hydrodynamics associated to the action in Eq.~\eqref{eq:SM-P-cont} is given in Eq.~(3) of the \emph{Letter}, here written explicitly 
\begin{equation}\label{eq: FH_AMFT}
    \partial_t\psi =  \partial_{x} \left[ \partial_x\psi - \mathrm{Pe}\,u\,\psi \right] - \frac{1}{2}\partial_u \psi - 
   \partial_x\eta_x - \partial_u\eta_u
\end{equation}
with the same noises $\eta_x$ and $\eta_u$ as for RTPs, see Eqs.~\eqref{eq:fh_rtp_mesoscopic} and~\eqref{eq:etau rtp}. This phase-space hydrodynamics is equivalent to the hydrodynamics presented in \cite{2025_Mukherjee_Hydrodynamics} in terms of number density and polarisation. The absence of hierarchy to higher moments is due to the discrete nature of the phase-space $(x,u)$ with $u=\pm 1$.

\emph{Remark:} Hydrodynamics for a quasi-one-dimensional lattice gas with simple exclusion interaction was presented in \cite{2025_Mukherjee_Hydrodynamics} in terms of number density $\rho(x,t)$ and polarisation $m(x,t)$. It was derived~\cite{2025_Mukherjee_Hydrodynamics} using local averaging in a diffusion dominated scale $\ell$ where particle positions with different self-propulsions are distributed as in the passive two-species exclusion process. When written in the phase-space, the corresponding hydrodynamics yields
\begin{equation}\label{eq: FH_AMFT_Int}
    \partial_t \psi = \partial_x\Big[(1-\rho)\,\partial_x \psi + \psi\,\partial_x \rho
    -  (1-\rho)\,\mathrm{Pe}\, u\,\psi\Big]
    - \frac{1}{2}\,\partial_u \psi - 
   \partial_x\eta_x - \partial_u\eta_u\,,
\end{equation}
with $\rho = \sum_{u=\pm1} \psi$, and where the additional terms compared to Eq.~\eqref{eq: FH_AMFT} come from the exclusion interactions, and only affect the $x$-component of the current. The above equation can be reformulated as
\begin{equation}\label{eq:lattice fhd}
    \partial_t \psi = \partial_x\!\left[ M(\psi)\left( \partial_x \frac{\delta \mathcal{F}}{\delta \psi} - \mathrm{Pe}\, u\right) -\eta_x \right] - \partial_u \left(\frac{1}{2}\,\psi + \eta_u\right)\,,
\end{equation}
with mobility $M(\psi) = \psi\big(1-\rho\big)$ for each species (orientation) and with the free energy
\begin{equation}
    \mathcal{F}[\psi] = \int \mathrm{d}x \left[ \sum_{u=\pm1} \psi \log \psi + (1-\rho)\log(1-\rho) \right],
\end{equation}
of the two-species symmetric exclusion process.

The interaction also modifies the noise $\eta_x$ which is a zero mean Gaussian white noise with
\begin{equation}\label{eq:etax lattice}
    \langle \eta_x(x,u,t)\,\eta_x(x',u',t') \rangle = \frac{2}{\ell}\,M\big(\psi(x,u,t)\big)\,
    \delta_{u,u'}\,\delta(x-x')\,\delta(t-t')\,,
\end{equation}
while the tumbling noise $\eta_u$ remains identical to that of non-interacting particles in Eq.~\eqref{eq:etau rtp}.

\emph{Remark:} The hydrodynamics of Eq.~\eqref{eq: FH_AMFT_Int} is obtained~\cite{2025_Mukherjee_Hydrodynamics} within a local product measure approximation. The non-gradient nature of the dynamics actually generates corrections beyond this approximation.
Extending the two-dimensional analysis of~\cite{2023_mason_Exact} to one dimension and writing it in phase space, we expect a hydrodynamics that preserves the structure of Eq.~\eqref{eq:lattice fhd} but with a mobility matrix with non-zero off-diagonal components involving the self-diffusion,
\begin{equation}\label{eq:lattice fhd2}
    \partial_t \psi = \partial_x\!\left[ \sum_{v=\pm1} M_{uv}(\psi)\left( \partial_x \frac{\delta \mathcal{F}}{\delta \psi(x,v,t)} - \mathrm{Pe}\, v\right) -\eta_x \right] - \partial_u \left(\frac{1}{2}\,\psi + \eta_u\right),
\end{equation}
with the mobility matrix
\begin{equation}\label{eq:mobility matrix2}
    M_{uv}(\psi) = d_s(\rho)\,\psi(x,u,t)\,\delta_{u,v} + \left(\frac{1-d_s(\rho)}{\rho}-1\right)\psi(x,u,t)\,\psi(x,v,t),
\end{equation}
and where $d_s(\rho)$ is the self-diffusion coefficient of a tagged particle in the passive limit (two-species symmetric exclusion process on the two lane ladder at density $\rho$), while the noise covariance gets appropriately modified
\begin{equation}\label{eq:etax lattice2}
    \langle \eta_x(x,u,t)\,\eta_x(x',v,t') \rangle = \frac{2}{\ell}\,M_{uv}\big(\psi(x,t)\big)\,\delta(x-x')\,\delta(t-t')\,.
\end{equation}

\emph{Remark:} Another active lattice model was studied in Refs.~\cite{2018_kourbane-houssene_Exact,2023_agranov_Macroscopic}, in which the symmetric moves occur with rate $\ell^2/\tau$ irrespective of whether the neighboring site is empty or occupied, in the latter case exchanging the two particles. Its hydrodynamics, derived in Ref.~\cite{2023_agranov_Macroscopic}, reads in terms of the phase-space density and in our units
\begin{equation}
    \partial_t\psi = \partial_x^2\psi - \mathrm{Pe}\,u\,\partial_x\big[(1-\rho)\,\psi\big] - \frac{1}{2}\,\partial_u\psi - \partial_x\eta_x - \partial_u\eta_u\,.
    \label{eq:swap_psi}
\end{equation}
Compared with Eq.~\eqref{eq: FH_AMFT_Int}, the only change is in the diffusive term: $(1-\rho)\,\partial_x^2\psi + \psi\,\partial_x^2\rho$ is replaced by $\partial_x^2\psi$. The tumbling term, together with its Poissonian noise~\eqref{eq:etau rtp}, is unchanged.

Similarly to Eq.~\eqref{eq:lattice fhd}, Eq.~\eqref{eq:swap_psi} can be written in terms of the same free energy $\mathcal{F}[\psi]$,
\begin{equation}
    \partial_t\psi = \partial_x\Big[\sum_{v=\pm1} M_{uv}(\psi)\,\partial_x\frac{\delta\mathcal{F}}{\delta\psi(x,v)} - \mathrm{Pe}\,u\,(1-\rho)\,\psi\Big] - \frac{1}{2}\,\partial_u\psi - \partial_x\eta_x - \partial_u\eta_u\,,
    \label{eq:swap_F}
\end{equation}
but with a mobility matrix $M_{uv}(\psi) = \psi(x,u)\big[\delta_{u,v} - \psi(x,v)\big]$, for which $\sum_v M_{uv}\,\partial_x\big(\delta\mathcal{F}/\delta\psi(x,v)\big) = \partial_x\psi(x,u)$. Unlike in Eq.~\eqref{eq:lattice fhd}, the propulsion term is not multiplied by this mobility: it keeps the factor $(1-\rho)\,\psi$, because exchanges are unbiased and self propulsion still requires an empty site.

The same change appears in the covariance of the conserved noise, which replaces Eq.~\eqref{eq:etax lattice} by
\begin{equation}
    \langle\eta_x(x,u,t)\,\eta_x(x',u',t')\rangle = \frac{2}{\ell}\,M_{uu'}\big(\psi(x,t)\big)\,\delta(x-x')\,\delta(t-t')\,.
    \label{eq:swap_noise}
\end{equation}

In Refs.~\cite{2018_kourbane-houssene_Exact,2023_agranov_Macroscopic}
the model is defined on a ring of $L$ sites with exchange rate $D_0$,
self-propulsion rate $\lambda/L$ and tumbling rate $\gamma/L^2$.
Comparing with our parametrization, in which these rates are
$\ell^2/\tau$, $\ell_p/\tau$ and $1/(2\tau)$, respectively, gives
\begin{equation}
    \tau=\frac{L^2}{2\gamma}\,,\qquad
    \ell=L\sqrt{\frac{D_0}{2\gamma}}\,,\qquad
    \ell_p=\frac{\lambda L}{2\gamma}\,,\qquad
    \mathrm{Pe}=\frac{\ell_p}{\ell}=\frac{\lambda}{\sqrt{2D_0\gamma}}\,,
\end{equation}
with lengths measured in units of the lattice spacing. The limit
$L\to\infty$ at fixed $(D_0,\lambda,\gamma)$ is therefore the limit
$\ell\to\infty$ at fixed $\mathrm{Pe}$. Since the density per site
$\bar\rho$ is of order one, the ratio of diffusive to propulsive time
over the interparticle distance, $\mathrm{Pe}/(\ell\bar\rho)$, is of
order $1/L$: the scaling of rates with system size is in the regime
$\ell\bar\rho\gg\mathrm{Pe}$ discussed in the \emph{Letter}, where it
is reached with fixed microscopic rates.

\section{Active Brownian Particles}
We here show that our construction extends immediately beyond one dimension for two-dimensional active Brownian particles. An active Brownian particle's position $\mathbf X_i(s)$ and orientations $\theta_i(s)$ evolve according to
\begin{equation}
    \dot{\mathbf X}_i(s)=v_0\,\mathbf e(\theta_i)+\sqrt{2D}\,\boldsymbol\xi_i(s),
    \qquad
    \dot\theta_i(s)=\sqrt{2D_r}\,\chi_i(s),
    \label{eq:abp_sde}
\end{equation}
where $\mathbf e(\theta)=(\cos\theta,\sin\theta)$, and $\boldsymbol\xi_i$, $\chi_i$ are independent Gaussian white noises with zero mean and unit variance. The persistence time is $\tau=D_r^{-1}$.

Following Dean's method, the empirical phase-space density $\Psi(\mathbf X,\theta,s)=\sum_i\delta(\mathbf X-\mathbf X_i)\,\delta(\theta-\theta_i)$ obeys the exact equation (see, e.g.,~\cite{2015_solon_Active,Dinelli_2024})
\begin{equation}
    \partial_s\Psi=-v_0\,\mathbf e(\theta)\cdot\nabla_{\mathbf X}\Psi+D\,\nabla_{\mathbf X}^2\Psi+D_r\,\partial_\theta^2\Psi
    -\nabla_{\mathbf X}\cdot\big(\sqrt{2D\Psi}\,\boldsymbol\eta_X\big)-\partial_\theta\big(\sqrt{2D_r\Psi}\,\eta_\theta\big),
    \label{eq:abp_dean}
\end{equation}
where $\boldsymbol\eta_X$ and $\eta_\theta$ are independent Gaussian white noises with covariance $\delta(\mathbf X-\mathbf X')\,\delta(\theta-\theta')\,\delta(s-s')$.

We rescale length by $\ell$ and time by $\tau$, leaving the dimensionless orientation unchanged:
\begin{equation}
    \Psi(\mathbf X,\theta,s)\equiv\psi(\mathbf x,\theta,t),\qquad \mathbf x=\mathbf X/\ell,\qquad t=s/\tau .
    \label{eq:abp_rescaling}
\end{equation}
We obtain
\begin{equation}
    \partial_t\psi=-\nabla_{\mathbf x}\cdot\Big[\mathrm{Pe}\,\mathbf e(\theta)\,\psi-\,\nabla_{\mathbf x}\psi+\frac{\sqrt{2}}{\ell}\sqrt\psi\;\hat{\boldsymbol\eta}_x\Big]
    +\partial_\theta\Big[\partial_\theta\psi-\frac{\sqrt2}{\ell}\sqrt\psi\;\hat\eta_\theta\Big],
    \label{eq:abp_fhd}
\end{equation}
with $\mathrm{Pe}=v_0\tau/\ell$, and $\hat{\boldsymbol\eta}_x$, $\hat\eta_\theta$ unit white noises in $(\mathbf x,\theta,t)$.

\section{The initial condition}\label{sec:initial}
Here, we present a derivation of the large deviation asymptotic of the probability of the initial phase space density used in the \emph{Letter}. There are different ways of obtaining this result~\cite{2007_Derrida_Non,2025_kethepalli_Ballistic}; we present one that illustrates its large scale nature. We present it for RTPs, for which $u=\pm1$ and $\psi(x,u)=v_0\Psi(\ell x, v_0 u)$; and similarly for AOUPs, with $\psi(x,u)=v_0\Psi(\ell x,v_0u)$, the steps are identical with the sum over $u$ replaced by an integral and each cell $\mathrm{d}x$ replaced by $\mathrm{d}x\,\mathrm{d}u$.

In both cases, the rescaled density $\psi(x,u)$ is defined such that the number of particles with propulsion $u$ in an interval $\mathrm{d}x$ of the rescaled coordinate, of physical size $\ell\,\mathrm{d}x$, is $\ell\,\psi(x,u)\,\mathrm{d}x$. We assume that the particles are initially placed independently according to a Poisson process with mean rescaled density $\bar{\psi}(x,u)$, which is a piecewise smooth function. The mean number of particles in a hydrodynamic cell is then of order $\ell\gg1$, which ensures a large deviation principle for observables defined on these scales.

On the microscopic scale, this means that the number of particles with propulsion $u$ found in an infinitesimal interval $[X,X+\mathrm{d}X]$ is
\begin{equation}
  \Psi_0(X,u)\,\mathrm{d}X =
    \begin{cases}
      1 & \text{with probability } \bar{\psi}(X/\ell,u)\,\mathrm{d}X\,,\\
      0 & \text{with probability } 1-\bar{\psi}(X/\ell,u)\,\mathrm{d}X\,,
    \end{cases}
    \label{eq:ic_micro}
\end{equation}
independently for disjoint intervals and for different $u$. Writing $X=\ell x$ and $\mathrm{d}X=\ell\,\mathrm{d}x$ in Eq.~\eqref{eq:ic_micro}, the empirical initial rescaled density $\psi_0^{\rm emp}(x,u)=\Psi_0(\ell x,u)$ satisfies, in the limit $\mathrm{d}x\to0$,
\begin{equation}
  \psi_0^{\rm emp}(x,u)\,\mathrm{d}x =
    \begin{cases}
      \ell^{-1} & \text{with probability } \ell\,\bar{\psi}(x,u)\,\mathrm{d}x\,,\\
      0 & \text{with probability } 1-\ell\,\bar{\psi}(x,u)\,\mathrm{d}x\,.
    \end{cases}
    \label{eq:ic_bernoulli}
\end{equation}

The probability of a given smooth profile $\psi_0(x,u)$ is obtained by averaging over the random initial configuration
\begin{equation}
    P[\psi_0] = \left\langle \prod_{x,u}\delta\big(\psi_0(x,u)-\psi_0^{\rm emp}(x,u)\big)\right\rangle .
    \label{eq:ic_delta}
\end{equation}
Using the integral representation $\delta(z)=\frac{1}{2\pi\,\mathrm{i}}\int_{-\infty\mathrm{i}}^{\infty\mathrm{i}}\mathrm{d}\hat{\psi}_0\,\ee^{\hat{\psi}_0 z}$ for each delta function, with one conjugate variable $\hat{\psi}_0(x,u)$ for each $x$ and $u$, we write
\begin{equation}
    \prod_{x,u}\delta\big(\psi_0(x,u)-\psi_0^{\rm emp}(x,u)\big)
    = \int \mathcal{D}\hat{\psi}_0\,
    \exp\!\left(\sum_u\int\mathrm{d}x\,\hat{\psi}_0(x,u)\big[\psi_0(x,u)-\psi_0^{\rm emp}(x,u)\big]\right),
\end{equation}
where the factors $1/(2\pi)$ are absorbed in the measure $\mathcal{D}\hat{\psi}_0$. Inserting this in Eq.~\eqref{eq:ic_delta}, only the term with $\psi_0^{\rm emp}$ depends on the random configuration, so that
\begin{equation}
    P[\psi_0] = \int \mathcal{D}\hat{\psi}_0\,
\exp\!\left(\sum_u\int\mathrm{d}x\,\hat{\psi}_0\psi_0\right)
    \left\langle \exp\!\left(-\sum_u\int\mathrm{d}x\,\hat{\psi}_0\,\psi_0^{\rm emp}\right)\right\rangle .
\end{equation}
Completing the average using~\eqref{eq:ic_bernoulli} and rescaling $\hat{\psi}_0\to\ell\,\hat{\psi}_0$, we get
\begin{equation}
    P[\psi_0] = \int \mathcal{D}\hat{\psi}_0\,\exp\!\left(-\ell\,\mathcal{F}[\hat{\psi}_0,\psi_0]\right),
\end{equation}
where
\begin{equation}
    \mathcal{F}[\hat{\psi}_0,\psi_0] = \sum_u\int\mathrm{d}x\left[-\hat{\psi}_0(x,u)\psi_0(x,u) + \bar{\psi}(x,u)\left(1-\ee^{-\hat{\psi}_0(x,u)}\right)\right].
\end{equation}
For large $\ell$, the integral over $\hat{\psi}_0$ is dominated by the saddle point $\delta\mathcal{F}/\delta\hat{\psi}_0=0$, which gives
\begin{equation}
    P[\psi_0] \simeq \ee^{-\ell\,\mathcal{F}[\psi_0]}\,,\qquad
    \mathcal{F}[\psi_0] = \sum_u\int\mathrm{d}x\left[\psi_0\ln\!\left(\frac{\psi_0}{\bar{\psi}}\right) + \bar{\psi} - \psi_0\right].
    \label{eq:ic_ldp}
\end{equation}
The rate function is the relative entropy of $\psi_0$ with respect to $\bar{\psi}$, and equals $\mathcal{F}[\psi_0]$ of the \emph{Letter}, with $f(r)=r\ln r-r$. 

\section{Current statistics via truncation of hierarchy}

Here, we demonstrate how an approximation in terms of number density and polarization fields alone fails to reproduce exact AOUP current statistics obtained from phase-space hydrodynamics.

The underlying hierarchy truncation can be carried out following the discussion in \cite{2015_barre_Motility,Caprini_2018}. We start from the AOUP fluctuating hydrodynamic equation
\begin{equation}
    \partial_t\psi
    =
    -\mathrm{Pe}\,\partial_x(u\psi)
    +\partial_u(u\psi)
    +\partial_x^2\psi+\partial_u^2\psi
    -\partial_x\eta_x-\partial_u\eta_u,
\end{equation}
and project it onto the number density
$\rho(x,t)=\int du\,\psi(x,u,t)$
and polarization
$m(x,t)=\int du\,u\psi(x,u,t)$,
obtaining
\begin{align}
    \partial_t\rho
    &=
    \partial_x^2\rho-\mathrm{Pe}\,\partial_xm
    -\partial_x\xi_0,
    \label{eq: truncated_1}\\
    \partial_tm
    &=
    \partial_x^2m-m-\mathrm{Pe}\,\partial_xh
    -\partial_x\xi_1+\zeta_0,
    \label{eq: truncated_2}
\end{align}
where $\xi_0=\int du\,\eta_x$,
$\xi_1=\int du\,u\eta_x$,
and $\zeta_0=\int du\,\eta_u$ are the projected noises with zero mean and instantaneous covariances
\begin{align}
    \langle\zeta_0(x,t)\zeta_0(x',t')\rangle
    &=
    \frac{2\rho(x,t)}{\ell}
    \delta(x-x')\delta(t-t'),\\
    \langle\xi_0(x,t)\xi_0(x',t')\rangle
    &=
    \frac{2\rho(x,t)}{\ell}
    \delta(x-x')\delta(t-t'),\\
    \langle\xi_0(x,t)\xi_1(x',t')\rangle
    &=
    \frac{2m(x,t)}{\ell}
    \delta(x-x')\delta(t-t'),\\
    \langle\xi_1(x,t)\xi_1(x',t')\rangle
    &=
    \frac{2h(x,t)}{\ell}
    \delta(x-x')\delta(t-t'),
\end{align}
where we have defined $h=\int du\,u^2\psi$. The covariances between $\zeta_0$ and either $\xi_0$ or $\xi_1$ vanish. These expressions follow from the statistical properties of $\eta_x$ and $\eta_u$.

Note that both the polarization equation and the noise $\xi_1$ depend on the higher moment $h$. To close the hierarchy in terms of $m$ and $\rho$, we use a closure scheme for AOUPs discussed in \cite{Caprini_2018}, in which the second moment is approximated as $h\simeq\rho$.

This truncation leads to a discrepancy even at the level of the average current $\langle Q_T\rangle$, which can be computed straightforwardly by taking averages of Eqs.~\eqref{eq: truncated_1} and \eqref{eq: truncated_2} and using the closure:
\begin{align}
    \partial_t\langle\rho\rangle
    &=
    \partial_x^2\langle\rho\rangle
    -\mathrm{Pe}\,\partial_x\langle m\rangle,\\
    \partial_t\langle m\rangle
    &=
    \partial_x^2\langle m\rangle-\langle m\rangle
    -\mathrm{Pe}\,\partial_x\langle\rho\rangle.
\end{align}
For the same stationary Gaussian initial propulsion distribution as in the exact calculation, solving these equations for the initial condition
$\langle\rho(x,0)\rangle=\rho_a\Theta(-x)+\rho_b\Theta(x)$
and $\langle m(x,0)\rangle=0$ leads to the average current
\begin{align}
    \langle Q_T\rangle_{\mathrm{tr}}
    &=
    \ell\int_0^\infty dx\,
    \left[
    \langle\rho(x,T)\rangle-\langle\rho(x,0)\rangle
    \right]\nonumber\\
    &=
    \ell(\rho_a-\rho_b)
    \int_0^\infty\frac{dk}{\pi k^2}
    \left[
    1-e^{-(k^2+\frac12)T}
    \left\{
    \cosh(\omega_kT)
    +\frac{\sinh(\omega_kT)}{2\omega_k}
    \right\}
    \right],
\end{align}
with $\omega_k=\sqrt{\frac14-\mathrm{Pe}^2k^2}$,
whereas the exact average is given by
\begin{align}
    \langle Q_T\rangle_{\mathrm{AOUP}}
    =
    \ell(\rho_a-\rho_b)
    \sqrt{\frac{T+\mathrm{Pe}^2(T-1+e^{-T})}{\pi}}.
    \label{eq: average_current_aoup}
\end{align}
For nonzero activity and unequal initial densities, the truncated description does not reproduce this exact finite-time dependence. In fact, $\langle Q_T\rangle_{\mathrm{tr}}=\ell(\rho_a-\rho_b)\tilde\nu_T$
coincides with the exact RTP result: the closure $h\simeq\rho$ effectively
replaces the Gaussian propulsion by $u=\pm1$. In the ballistic regime
$\mathrm{Pe}^{-2}\ll T\ll1$, this overestimates the mean current by the
factor $\sqrt{\pi/2}\approx1.25$; for the parameters of Fig.~1 of the
\emph{Letter}, the deviation is maximal, about $24\%$, near $T\approx0.1$. However, both predictions share the same leading long-time behaviour,
\begin{align}
    \langle Q_T\rangle_{\mathrm{tr}}
    \sim
    \langle Q_T\rangle_{\mathrm{AOUP}}
    \sim
    \ell(\rho_a-\rho_b)
    \sqrt{\frac{(1+\mathrm{Pe}^2)T}{\pi}}.
\end{align}

\section{Drift diffusion approximation}

We next compare our results with the drift--diffusion approximation of active-matter hydrodynamics~\cite{Dinelli_2024}, considering non-interacting AOUPs. This approach first eliminates the propulsion variable from the single-particle dynamics and describes the system at long times. For our AOUPs following Eqs.~\eqref{eq:Gen_langevian} and \eqref{eq: V_dynamics_aoup}, the resulting effective Brownian description is
\begin{align}
    \dot{X}_i=\sqrt{2D_{\mathrm{eff}}}\,\xi_i(s),
    \qquad
    D_{\mathrm{eff}}=D+v_0^2\tau,
\end{align}
where the $\xi_i$ are independent Gaussian white noises with unit covariance.

Applying Dean's construction to this effective dynamics for the density $
\varrho(X,s)=\sum_i\delta(X-X_i(s))$, and rescaling it with $
\rho(x,t)=\varrho(\ell x, \tau t)
$ gives
\begin{align}
    \partial_t\rho
    =(1+\mathrm{Pe}^2)\partial_x^2\rho-\partial_x\eta,
\end{align}
where $\eta$ is a zero-mean Gaussian noise with covariance
\begin{align}
    \langle\eta(x,t)\eta(x',t')\rangle
    =
    \frac{2(1+\mathrm{Pe}^2)\rho(x,t)}{\ell}
    \delta(x-x')\delta(t-t').
\end{align}
Averaging the fluctuating hydrodynamics equation and solving for the initial step profile gives the mean integrated current
\begin{align}
    \langle Q_T\rangle_{\rm drift-diff}
    =
    \ell(\rho_a-\rho_b)
    \sqrt{\frac{(1+\mathrm{Pe}^2)T}{\pi}},
\end{align}
which, for non-zero activity and unequal initial densities, again differs from the exact mean current in Eq.~\eqref{eq: average_current_aoup} at finite $T$ by a factor $\sqrt{(1+\mathrm{Pe}^2)T/[T+\mathrm{Pe}^2(T-1+\mathrm{e}^{-T})]}$,
about $4.5$ at $T=0.1$ for the parameters of Fig.~1 of the \emph{Letter}, and approaching $\sqrt{1+\mathrm{Pe}^2}$ as $T\to0$, and by construction recovers only the leading asymptotic behaviour at long times. 

\bibliography{References}